\documentclass{preprint}

\usepackage{graphicx}
\usepackage{amsmath}
\usepackage{amssymb}
\newcommand{\DV}{\Delta V}
\newcommand{\Eh}{E_\mathrm{hull}}

\begin{document}

\title{Model-Free Stability Rules in Intermetallics from Simple Geometrical Packing}

\author{
    Ye Wen$^{1}$,
    Daniel Schwalbe-Koda$^{1,*}$\\
    \vspace{1em}
    \normalfont{
        \small
        $^{1}$
        Department of Materials Science and Engineering, University of California, Los Angeles, CA, USA\\
        $^{*}$
        E-mail: dskoda@ucla.edu
    }
}

\maketitle

\begin{abstract}
Data-driven searches have proposed millions of stable inorganic crystals, but rarely derive new physical principles to explain trends among proposed structures and properties.
Here, we show that a single geometric descriptor, the hard-sphere packing factor, can efficiently propose stable intermetallic compounds without any training data.
Across 8,715 binary and ternary d- and f-block intermetallics in the Materials Project, we show that compounds that contract relative to Zen's law tend to lie closer to the convex hull.
Using this information, we create packing maps for 920 prototypes to design new structures, showing that about half of the densest candidates lie within 100 meV atom$^{-1}$ of the hull.
After filtering the candidates for novelty against four major databases and recomputing all convex hulls with density functional theory, we found 485 novel binary and ternary structures that lie below the hull of known phases in chemical systems that have been searched for decades, on par with recent generative models despite fitting no parameters.
This work provides a cheap, physically interpretable baseline for judging generative and machine-learned discovery and a physical intuition to crystal structure stability.
\end{abstract}

\section{Introduction}

Computational methods are core tools in materials science, enabling the identification of atomic-scale mechanisms, simulation of structure-property relationships, elucidation of experimental data, and the prediction of promising compounds before they are realized.
High-throughput screening infrastructures, machine learning interatomic potentials (MLIPs), and generative models are some of the developments in the two decades that propose new structures at a scale far beyond what experiment alone can explore.\cite{Curtarolo2005,Hart2013,Jain2013,Curtarolo2012,Saal2013,Wang2021,Schmidt2023,Merchant2023,Zeni2025,Riebesell2025,Cheng2026}
Despite these key advances, the effectiveness of proposing new structures via computational methods has been questioned in practice, as novelty can be a subjective quantity\cite{Cheetham2024} and simple baselines such as enumeration of known prototypes can produce stable compounds about as often as generative models.\cite{Szymanski2025,negishi2026substitution}
Therefore, the efficacy of proposing new structures by uncovering new physical mechanisms from data remains highly relevant even when pitted against generative models.

Intermetallic compounds are one class of materials that have been extensively studied due to their importance in technologies such as permanent magnets, catalysts, and superelastic materials.\cite{Sagawa1984,Gutfleisch2011,Furukawa2017,Otsuka2005}
Because intermetallics are ordered, this family of materials tends to be amenable to computational methods based in screening and generation.\cite{ye2022novel}
At the same time, theoretical investigation of the structural stability of intermetallic formation dates back almost a century.
For instance, Zen's law (the extension of Vegard's rule to volumes) states that the atomic volume of an ideal solid mixture often varies linearly with the atomic fraction of its constituents,\cite{Vegard1921,Zen1956}
but metallic mixtures tend to deviate from the ideal trend.
Pauling attributed this volume deviation in ordered compounds to electron transfer that raises the metallic valence and shortens the bonds, but concluded that, though a geometrical effect could play a role, it was challenging to separate from the electronic one.\cite{Pauling1987}
Similar conclusions were reached for solid solutions, where deviations have been fitted to the electronic part on a case-by-case basis.\cite{King1966,Lubarda2003,landa2021analytic}
Geometrical arguments explaining deviations from Zen's law were proposed for specific structures, from Laves's space-filling principle and Parth\'e's comparison of simple structure types against radius ratio to maps of the densest packings of spheres of two sizes.\cite{Laves1956,Parthe1961,Hopkins2011}
For instance, near stability windows, it was found that packing density increases correlate to more negative enthalpies of formation in the Ni--Ti system.\cite{Kozlov2006,Klopotov2008}
Nevertheless, these theoretical investigations focused on a few structure types rather than testing their principles across the compounds of a database to guide discovery.
Finally, it remains unclear whether theoretical principles can guide the search of new ordered metallic systems in the same way that data-driven searches have performed without physical intuition.

Here, we show that a simple structural packing descriptor is sufficient to propose a large number of new intermetallics overlooked by decades of materials simulation.
Used as a prior for proposing structures, hard-spheres packing is shown to be a reasonable estimator of intermetallic stability, identifying hundreds of binary and ternary structures below the convex hull of major DFT databases.
Because the descriptor needs no training data and is simple to compute, it provides a cheap, non-generative baseline against which discovery claims can be judged in the space of intermetallics.
Together, the results indicate that simple physical principles still have a place in materials discovery, and offer a route to relate physical principles to materials design.

\section{Results}\label{sec:results}

\subsection{Intermetallic stability and deviations from Zen's law}\label{sec:2.1}

Zen's law approximates the volume per atom of a compound by the composition-weighted average of its elemental volumes,
\begin{equation}
  V_\mathrm{Zen} = \sum_i x_i V_i, \label{eq:zen}
\end{equation}
where $x_i$ is the atomic fraction of element $i$ and $V_i$ its volume per
atom in the elemental ground state structure.
We quantify the deviation of a compound
with volume per atom $V$ from this ideal-mixing limit as
\begin{equation}
  \DV = \frac{V - V_\mathrm{Zen}}{V}, \label{eq:dv}
\end{equation}
so that $\DV < 0$ denotes a contraction upon formation.

\begin{figure}[htb!]
    \centering
    \includegraphics[width=0.85\linewidth]{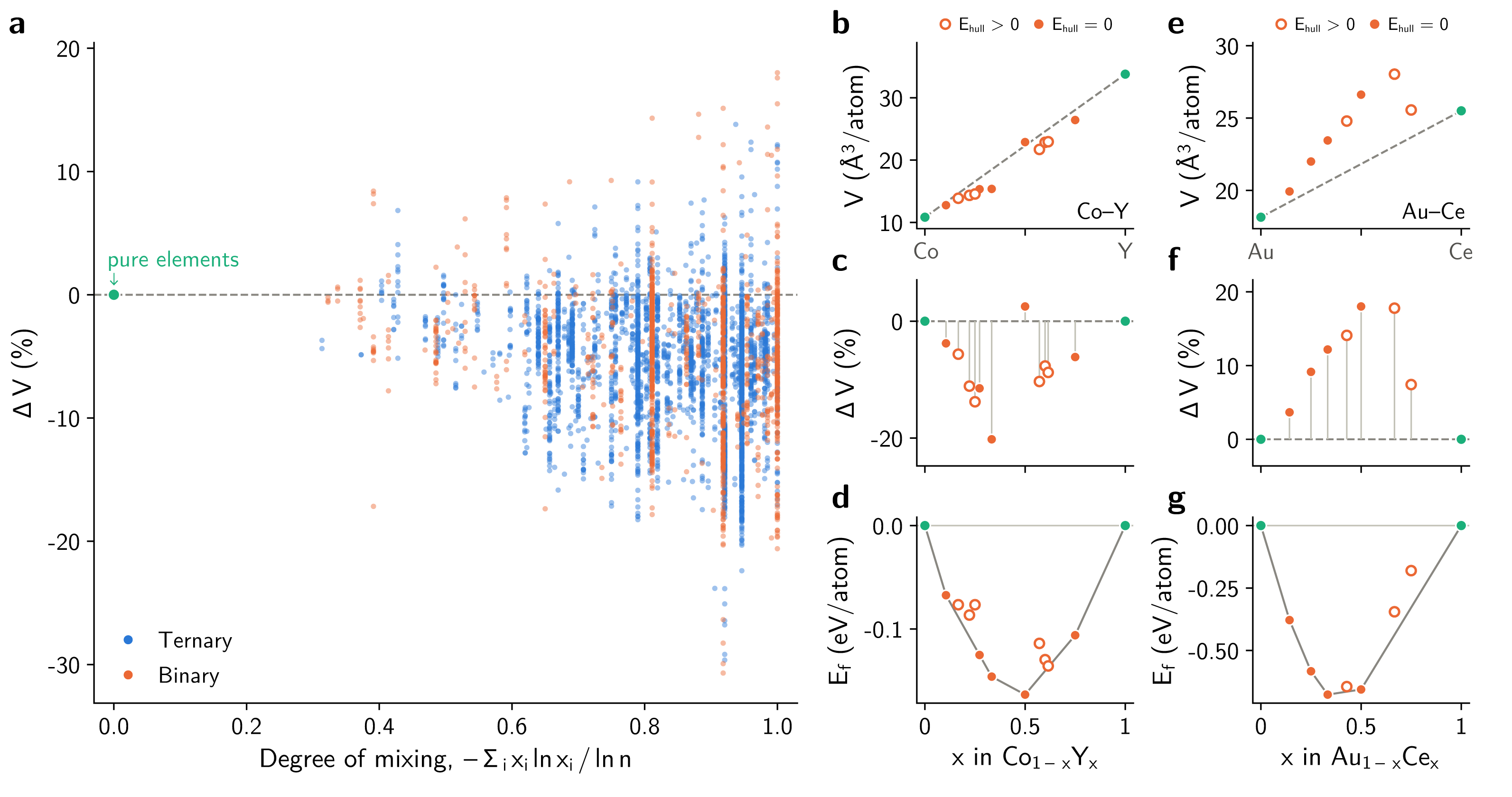}
    \caption{
    \textbf{Volume deviation of d- and f-block intermetallics.}
    \textbf{a}, $\DV$ against normalised degree of mixing for the on-hull MP compounds: binaries (orange), ternaries (blue) and pure elements (green).
    \textbf{b--g}, Co--Y (b--d) and Au--Ce (e--g), lowest-$\Eh$ structure at each composition: volume per atom (b, e), $\DV$ (c, f) and formation energy with the convex hull (d, g). Filled markers represent structures that lie on the hull, while open markers are structures above the hull. Dashed lines: Zen's law.}
    \label{fig:1}
\end{figure}

First, we evaluated whether negative deviations of $\DV$ against Zen's law are generally seen in binary and ternary intermetallics in the Materials Project (MP) dataset (Eqs~\eqref{eq:zen} and \eqref{eq:dv}), with volumes
taken from the structures relaxed with density functional theory (DFT) calculations.
Figure~\ref{fig:1}a shows that while the observed contraction is on average 5\,\%, intermetallics can experience from 30\% volume reduction to 20\% expansion with respect to their pure phases.
The triangular shape of Fig.~\ref{fig:1}a also reveals a clear correlation between the degree of mixing of a compound ($-\sum_i x_i \log x_i$) and the range of its volume deviation, where systems closer to equimolar composition exhibit a larger range of volume deviations.
Outliers exhibiting positive deviation are almost all Ce compounds, while those showing negative deviations are mostly Eu compounds, a result of the pure elemental references being skewed (the ground-state of pure Ce is denser than other lanthanides, Eu is unusually less dense).
Despite these trends, $\DV$ is not necessarily monotonic for single compositions.
Figures~\ref{fig:1}b--d exemplify this variation for the Co--Y system, where the C15 Laves phase YCo$_2$ exhibits $\DV = -20$\%, but YCo has $\DV > 0$ even though both lie on the convex hull of the system.
In contrast, Figs. \ref{fig:1}e--g show that, in Au--Ce, every compound shows $\DV > 0$ even though they are all on the convex hull.

\begin{figure}[htb!]
    \centering
    \includegraphics[width=0.85\linewidth]{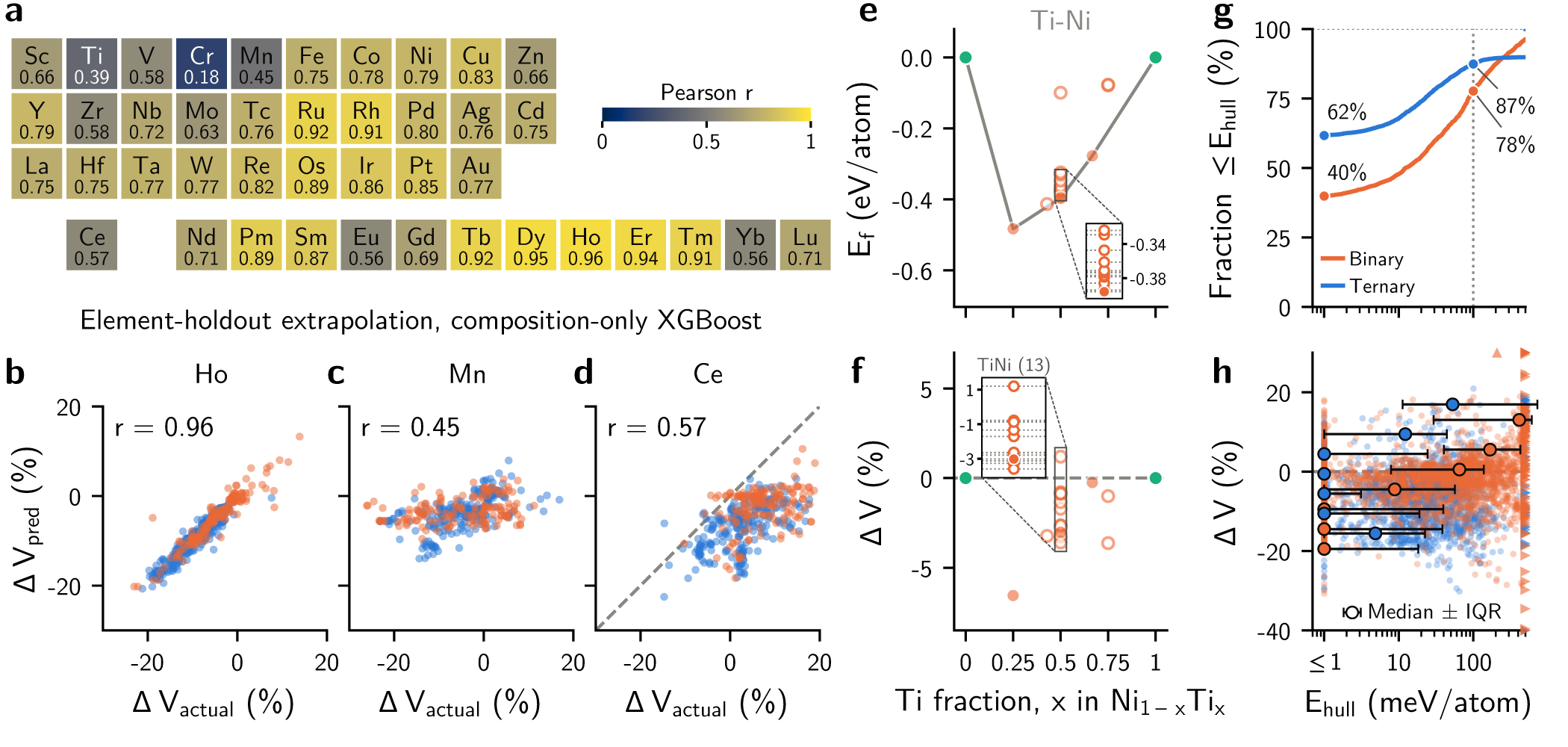}
    \caption{\textbf{Limits of composition-only $\DV$ prediction.}
    \textbf{a}, Pearson's correlation coefficient $r$ between ML-predicted and actual $\DV$ values from simulations for each held-out element (8,197 compounds).
    Hg and Pr are absent from the data set.
    Predicted vs. actual $\DV$ for \textbf{b}, Ho and \textbf{c}, Mn. Orange points are binaries, whereas blue ones are ternaries.
    \textbf{e}, Formation energy and convex hull of the 18 Ni--Ti structures; inset: the TiNi polymorphs near the hull.
    \textbf{f}, $\DV$ of the same structures; inset: the 13 TiNi polymorphs.
    \textbf{g}, Cumulative $\Eh$ of all binaries and ternaries; dotted line: 100 meV atom\textsuperscript{$-$1}.
    \textbf{h}, $\DV$ vs. $\Eh$; circles and whiskers give the median and interquartile range of $\Eh$ per $\DV$ bin. Triangles: compounds beyond the axis ranges, mostly hypothetical Immm ternaries.
    }
    \label{fig:2}
\end{figure}

If composition fully dictated $\DV$, as proposed by Pauling,\cite{Pauling1987}
in principle, trends in composition could be obtained by training machine learning (ML) models only on composition-based features.
To establish this baseline, we trained gradient-boosted trees on features from MagPie\cite{Ward2016} and evaluated them on data for intermetallics where all structures containing one of the elements were held out from the training data (Fig.~\ref{fig:2}a).
Generalization results for this leave-one-element-out test indicate a reasonable performance of the models, with a median Pearson's correlation coefficient of about 0.76.
Interestingly, heavy lanthanides and platinum-group metals are the best performers (Fig.~\ref{fig:2}b), whereas worst performers are Cr, Ti, and Mn.
Other elements, like Eu, Ce, and Gd, fail instead by a uniform offset of all their compounds, which may also relate to their outlier behavior discussed in the context of Fig.~\ref{fig:1}a.
This shows that meaningful trends in $\DV$ can be partly related to composition, but predictions vary largely across elements.

Despite the generally reasonable trends for a dataset of structures near the convex hull, composition-only models cannot comprehensively predict $\DV$ values due to polymorphism.
For instance, Figs.~\ref{fig:2}e,f show that the 13 TiNi polymorphs of the Ni--Ti system have one set of composition features and are reasonably close to the convex hull, but display both positive and negative values of $\DV$.
To test whether $\DV$ values are related to the energy above the convex hull $\Eh$, we correlated the data from Fig. \ref{fig:1}a with $\Eh$ calculated by the MP.
Figure ~\ref{fig:2}f shows that the MP dataset under analysis is heavily skewed toward low-energy configurations, where 40\% and 62\% of binaries and ternaries, respectively, exhibit $\Eh \leq 1$ meV atom$^{-1}$.
Interestingly, Fig.~\ref{fig:2}g shows that even though $\DV$ and $\Eh$ are not linearly correlated, a more negative $\DV$ is associated with a statistically lower $\Eh$ within the existing dataset for both binaries and, to an extent, ternaries.
Considering that designing stable inorganic crystal structures is a common target in computational materials science, this statistical association suggests one could propose novel intermetallics without relying on enumeration or generative models.

\subsection{Decoupling composition and geometry in packing for intermetallics}\label{sec:2.3}

\begin{figure}[htb!]
    \centering
    \includegraphics[width=0.7\linewidth]{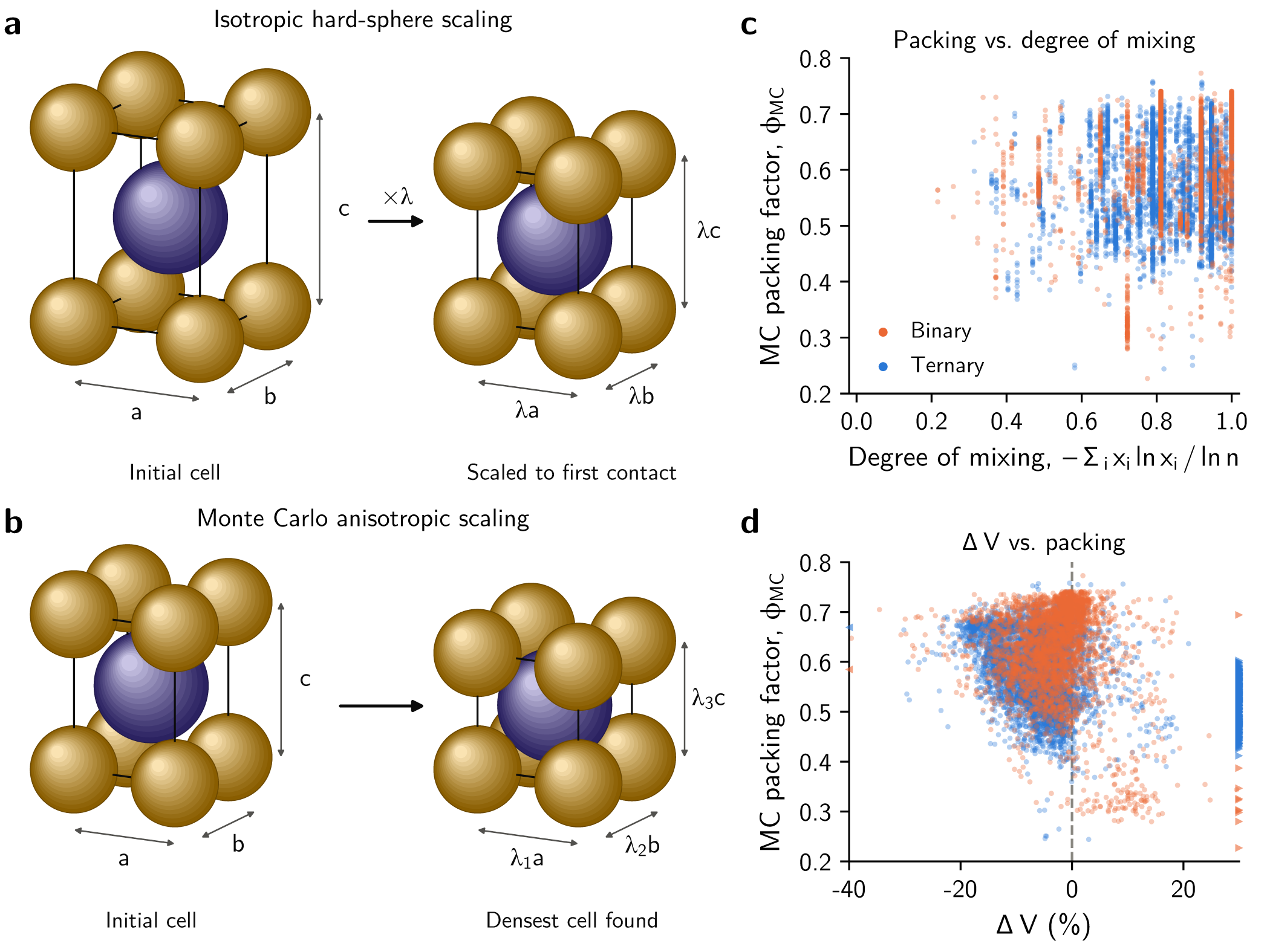}
    \caption{\textbf{Hard-sphere packing of intermetallics.}
    Scaling schemes for TaAu (P4/mmm; Ta violet, Au gold, radii to scale).
    \textbf{a}, Isotropic scaling by one factor \ensuremath{\lambda} (Methods) to the first contact.
    \textbf{b}, Monte Carlo scaling of each axis by its own factor, giving the densest overlap-free cell.
    \textbf{c}, $\phi$ vs. normalised degree of mixing and
    \textbf{d}, $\phi$ vs. $\DV$ for all 8,715 compounds in Fig. \ref{fig:1}a (binaries in orange color, ternaries in blue).
    In \textbf{d}, triangles represent compounds beyond the $\DV$ range; the dashed line is Zen's law.
    }
    \label{fig:3}
\end{figure}

$\DV$ holds potential as design objective, but Fig. \ref{fig:2} shows that directly predicting this value from compositions is insufficient for designing new structures due to polymorphism.
To address this issue, we decouple electronegativity effects from geometrical ones by calculating hard-sphere packing factors $\phi$ for intermetallics as surrogate for $\DV$.
Within this method, each atom is a hard sphere with fixed, per-element van der Waals radius (Table~\ref{tab:S_vdw_radii}).
Here, packing is computed in two steps: first, we apply an isotropic scaling to first contact of atoms (Fig.~\ref{fig:3}a).
Then, a Monte Carlo search scales the three axes independently while holding each compound's space group fixed (Fig.~\ref{fig:3}b), selecting the densest packed configuration for all cell shapes.

Figure~\ref{fig:3}c shows that, in contrast with $\DV$, packing factors $\phi$ are nearly independent of the degree of mixing, confirming the decoupling between structure and potential electronegativity effects shown in Fig. \ref{fig:1}a.
Furthermore, $\phi$ is not a direct predictor of $\DV$ (Fig.~\ref{fig:3}d), as high $\phi$ values sometimes lead to values of $\DV$ closer to 0\%.
However, very negative values of $\DV$ are only obtained with high $\phi$.
Thus, dense packing is not sufficient, but is still a necessary condition that separates strong from weak contraction values.
Final contraction values depend on the nature of bonds, such as charge transfer and d-band hybridization, which are typically inaccessible prior to screening methods based on first-principles calculations.

\subsection{Charting the design space for densely packed intermetallics}\label{sec:2.4}

\begin{figure}[htb!]
    \centering
    \includegraphics[width=0.8\linewidth]{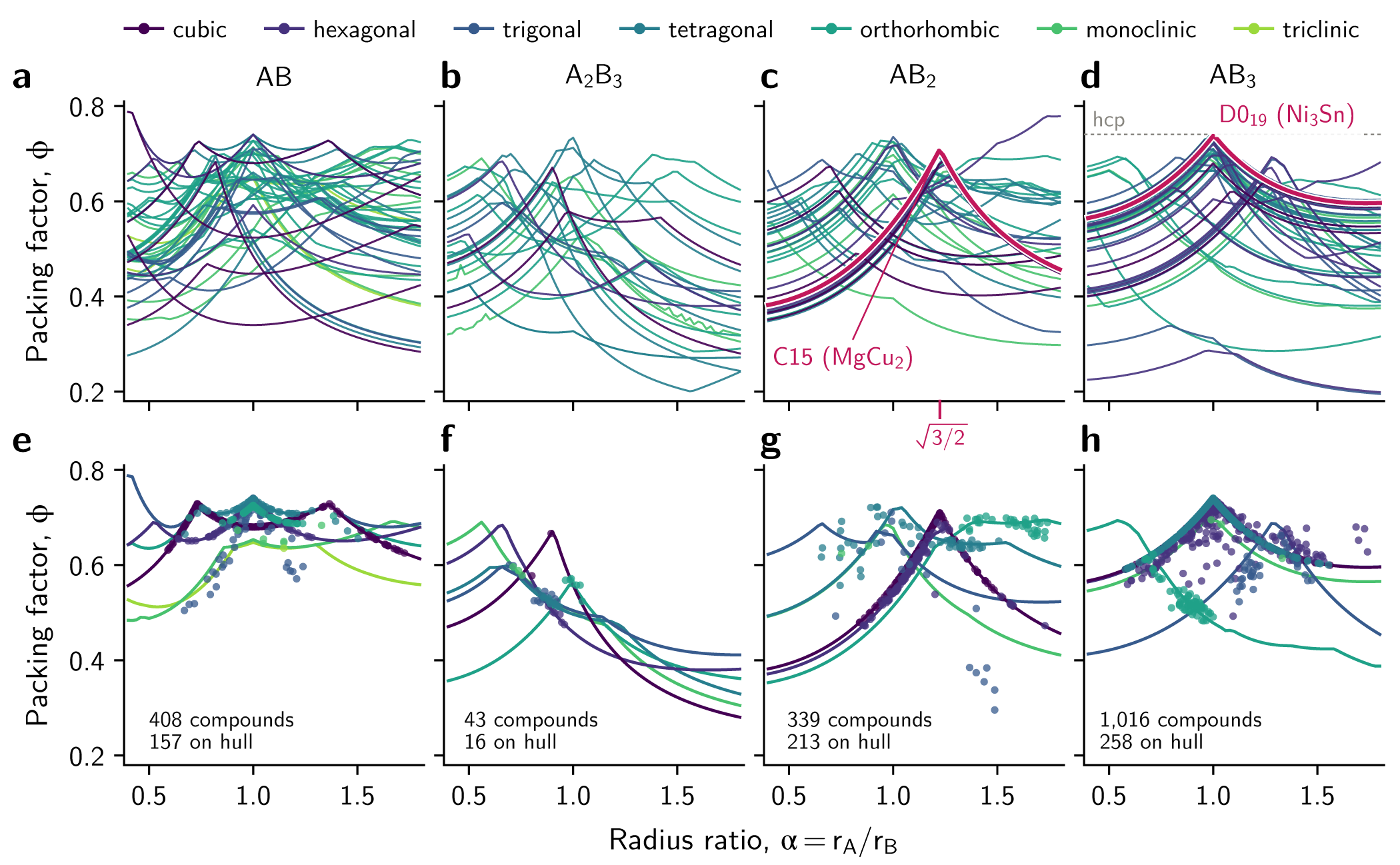}
    \caption{
        \textbf{Hard-sphere packing of binary prototypes.}
        $\phi$ vs. radius ratio \ensuremath{\alpha} = $r_A/r_B$ (A the minority element) for every binary prototype of stoichiometry:
        \textbf{a}, AB,
        \textbf{b}, A$_2$B$_3$,
        \textbf{c}, AB$_2$,
        and \textbf{d}, AB$_3$.
        We display only the densest curve per prototype, coloured by crystal system.
        \textbf{e--h}, The most populated prototype of each crystal system (above), with MP compounds (circles) at their own \ensuremath{\alpha} and per-material $\phi$.
    }
    \label{fig:4}
\end{figure}

For hard spheres at fixed fractional coordinates, $\phi$ depends only on the structure type and the ratio $\alpha = r_A/r_B$ between the radii $r_A$, $r_B$ of the atoms A, B.
Starting with all binary prototypes in the MP dataset, we computed the packing curve $\phi(\alpha)$ for all structures (Fig.~\ref{fig:4}a--d, more examples in Fig. ~\ref{fig:S_binary_sweeps}).
Across all compositions and space groups, we found that the prototype determines the ranges of accessible $\phi$ values, and that even identical compositions and radii can lead to completely different packing values.
Interestingly, most $\phi(\alpha)$ curves have cusps where an ideal $\alpha$ maximizes packing between structures.
This relates to well-studied results in the field of random packing,\cite{Torquato2010} but also explains trends in stability across inorganic crystals.
For instance, the curves recover known limits: the hexagonal D0\textsubscript{19} curve approaches ideal hcp packing (Fig. \ref{fig:4}d), and the cubic C15 Laves curve peaks at the classical ideal Laves ratio, $\sqrt{3/2}$, where it defines the AB\textsubscript{2} envelope (Fig.~\ref{fig:4}c).

When all binary systems in the MP dataset (regardless of energy above hull) are overlaid on a subset of $\phi(\alpha)$ curves (Fig.~\ref{fig:4}e--h), interesting trends are uncovered.
First, about a quarter of compounds lie within $\Delta\phi = 0.01$ of the densest curve at their $\alpha$ in Fig.~\ref{fig:4}a--d, suggesting that stable MP structures --- many of which are derived from the ICSD database --- often lie in extrema of packing.
Second, trigonal compounds have varying $c/a$ ratios after DFT relaxations, which may not correspond to the densest value on a per-prototype $\phi(\alpha)$.
Finally, some prototypes have free Wyckoff coordinates, so atom positions may differ from one compound to the next, but deviations are small within the curves.

\begin{figure}[htb!]
    \centering
    \includegraphics[width=0.75\linewidth]{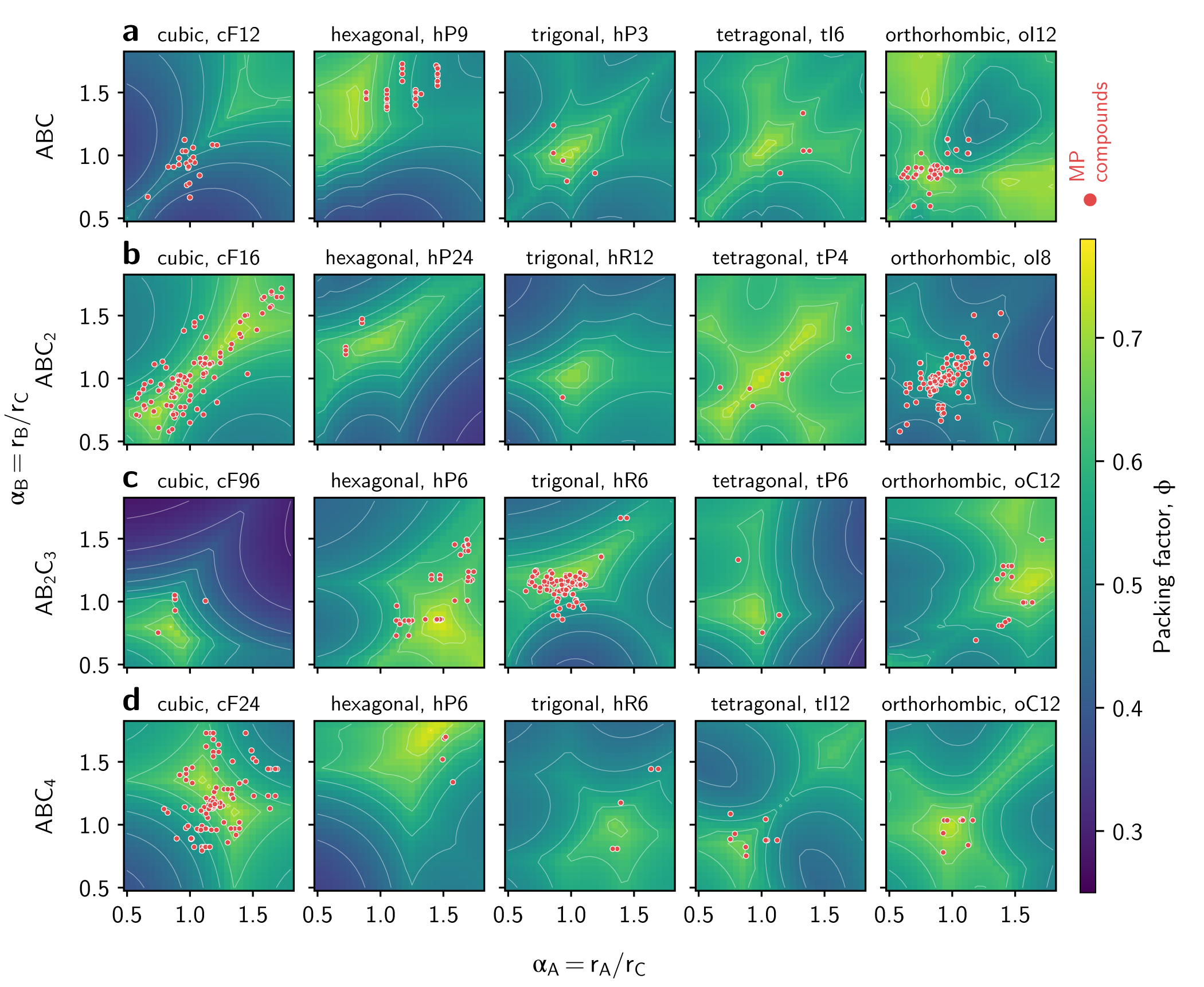}
    \caption{
        \textbf{Hard-sphere packing maps of ternary prototypes.}
        $\phi$ as a function of $\alpha_A$ = $r_A/r_C$ and $\alpha_B$ = $r_B/r_C$ for
        \textbf{a}, ABC,
        \textbf{b}, ABC$_2$,
        \textbf{c}, AB$_2$C$_3$,
        and \textbf{d}, ABC$_4$ prototypes as examples.
        Columns, left to right: cubic, hexagonal, trigonal, tetragonal, orthorhombic lattices.
        White contours levels represent variations of $0.05$ in $\phi$.
        Red dots: known MP compounds of each prototype.
    }
    \label{fig:5}
\end{figure}

Fig.~\ref{fig:5} and ~\ref{fig:S_ternary_maps} extend the analysis above to ternary prototypes.
With three elements, the $\alpha$ value becomes two-dimensional, ($\alpha_A$, $\alpha_B$) = ($r_A/r_C$, $r_B/r_C$), where we define C as the most abundant element.
In this case, each prototype becomes a map rather than a curve.
Surprisingly, even for a single stoichiometry, the maps of different prototypes have unrelated shapes (each row of Fig.~\ref{fig:5}):
some have a single maximum, some a ridge along $\alpha_A = \alpha_B$, some are two-lobed or saddle-shaped, and some exhibit broad, low plateaus.
Occupancy of MP structures on the ternary curves also differs between prototypes, but follow trends related to their binary counterparts.
Most Heusler compounds lie along the dense diagonal ridge of their map (Fig.~\ref{fig:5}b, cubic cF16 panel), whereas some compounds of other populous types sit well below their map's maximum, such as ABC oI12 (Fig.~\ref{fig:5}a, orthorhombic panel) and AB$_2$C$_3$ hR6 (Fig.~\ref{fig:5}c, trigonal panel).
In general, however, computed structures tend to lie at or near a maximum of packing.
Therefore, these $\phi(\alpha_A, \alpha_B)$ maps may guide which size ratios (and hence which compositions) are favored by each prototype even without electronic structure calculations or assumptions that relate to the nature of the interatomic bonds.

\subsection{Proposing novel structures with our packing factor prior}\label{sec:2.5}

\begin{figure}[htb!]
    \centering
    \includegraphics[width=\linewidth]{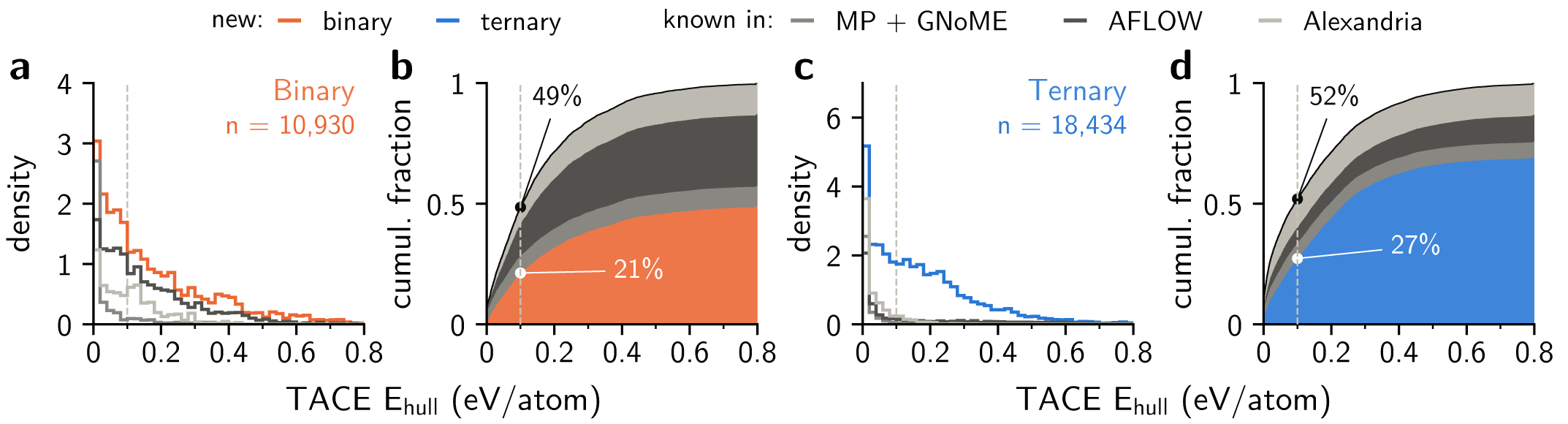}
    \caption{
        \textbf{MLIP-based stability of prototype candidates selected by packing.}
        $\Eh$ computed with the TACE MLIP for the top-5 densest candidates for
        \textbf{a,b}, binaries,
        and \textbf{c,d}, ternaries.
        Histogram (a, c) and stacked cumulative fraction (b, d) are normalised to all candidates of the panel.
        Values above 0.8~eV~atom$^{-1}$ are counted at the right edge.
        Orange (binary) and blue (ternary): novel candidates.
        Greys: candidates matching a structure in MP or GNoME, AFLOW or Alexandria.
        Dashed line: 0.10~eV~atom$^{-1}$.
        Percentages are the share of all (black) and novel (white) candidates.
        The random-five and least-dense-five controls are in Fig.~\ref{fig:S_novelty_cdf}.
    }
    \label{fig:6}
\end{figure}

Together, the previous sections show that:
(1) intermetallics often exhibit a volume reduction that deviates from Zen's law;
(2) $\DV$ can be traced back to both composition and geometrical factors;
(3) very negative $\DV$ values are only possible with high packing values and are usually associated with higher stability; and
(4) known intermetallics already lie close to extrema of packing values.
Based on these results, we propose that $\phi(\alpha)$ curves can be used as single physical descriptor when proposing new intermetallics structures.
To verify this hypothesis, we compiled all the binary and ternary prototypes from the MP dataset and ranked all (composition, prototype) pairs by their packing values, where $\alpha$ is determined by the composition alone.
Then, we relaxed the top-5 highest packed candidates with the universal machine learning interatomic potential (MLIP) TACE-OAM-7M,\cite{xu2025spectral} which exhibits one of the best performances in predicting $\Eh$ as of the time of this study.\cite{Riebesell2025}
For controlled experiments, in addition to selecting the top-5 densely packed prototypes per composition, we also relaxed 5 random prototypes and the 5 least densely packed prototypes.
Figure \ref{fig:6} summarizes the results from the top densely packed systems (see Fig. \ref{fig:S_novelty_cdf} for all results).
For binaries and ternaries alike, about half of the densest candidates exhibit $\Eh \leq 100$ meV atom$^{-1}$, as computed with the TACE potential, a figure of merit comparable with some of the best recent generative models for inorganic structures.\cite{Szymanski2025}
When compared to the control groups, binaries and ternaries tend to be closer to the convex hull if prototypes are denser compared to randomly sampled or least dense candidates, demonstrating that packing indeed works as a general prior for stability.

To account for novelty of the proposed structures, we matched every relaxed candidate against MP,\cite{Jain2013} the public GNoME releases,\cite{Merchant2023} AFLOW,\cite{Curtarolo2012} and Alexandria\cite{Wang2021} (grey bands in Figs.~\ref{fig:6},\ref{fig:S_novelty_cdf}).
Known structures concentrate at $\Eh \approx 0$ meV atom$^{-1}$, and often represent candidates that relaxed back into denser prototypes (see Figs. \ref{fig:4},\ref{fig:5}).
Nevertheless, we found that $\sim 21$\% of the proposed dense binaries are simultaneously not found in any of the datasets above (i.e., novel in a computational database sense) and exhibit $\Eh \leq 100$ meV atom$^{-1}$.
This number is even higher for ternaries, where up to 27\% of candidates satisfy novelty and stability criteria at once.
Whereas high novelty rates were not a target of this effort, which instead focused on the stability criteria, the remarkable number of unexplored binary and ternary intermetallic structures near the convex hull that escaped comprehensive high-throughput screening approaches\cite{Merchant2023} is striking.
To compare these results against the composition-only regression models from Section \ref{sec:2.1} predicting $\DV$ without accounting for geometry, we would have to screen 2.5 times more candidates (72,624 candidates versus the 29,364 candidates with packing screening) only to find at most 82\% of the metastable and novel structures found here.

To validate these results beyond MLIP-driven calculations, whose errors may lead to optimistic predictions of $E_h$,\cite{Bartel2020} we performed over 2,800 DFT structural relaxations of existing binaries and ternaries, including new candidates, using tight r$^2$SCAN settings (Methods).
Excluding the Gd systems, whose calculations often struggle with inconsistent magnetic states, 57.5\% of the proposed 843 candidates lay below the MP convex hull, and 99.2\% lay within 100 meV atom$^{-1}$ of it.
Most of the new structures under the MP convex hull (369 of 485) are at a composition where MP already has a stable phase, but our candidate is a lower-energy polymorph of an existing structure.
The other 116 sit at compositions where MP has no stable phase at all, and thus add a new point to the phase diagram.
When the Yb systems are also excluded (where the MLIPs exhibit higher inconsistent performance), the share of candidates correctly predicted to be below the hull rises to 69.2\% (444 of 642 candidates, 101 of them at new compositions), and 99.8\% lie within 100 meV atom$^{-1}$.

\begin{figure}[htb!]
    \centering
    \includegraphics[width=0.85\linewidth]{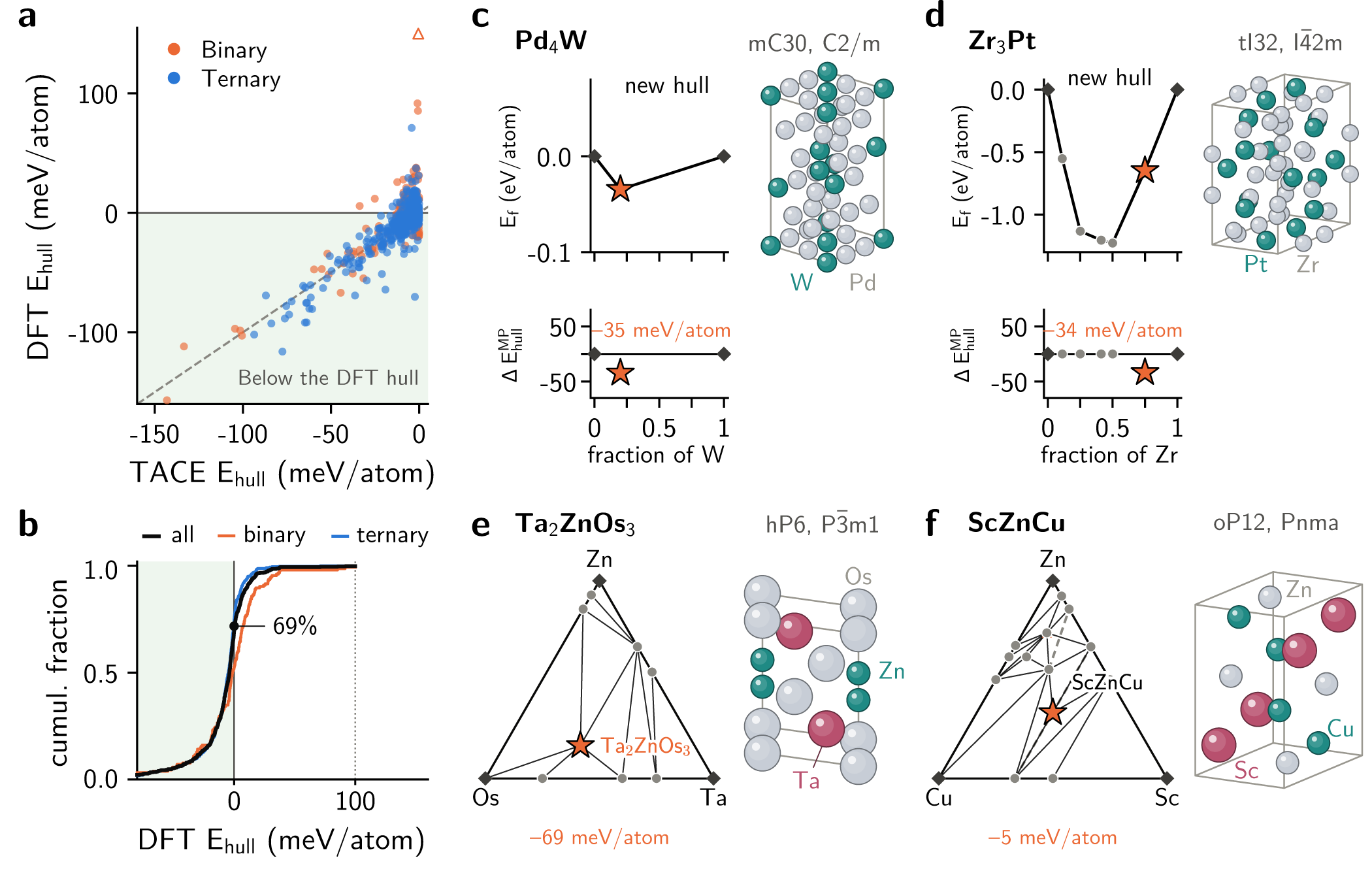}
    \caption{
        \textbf{DFT validation for the predicted candidates.}
        Novel candidates predicted to be below the hull of known phases according to MLIP-based energies, recomputed with r\textsuperscript{2}SCAN along with every stable MP phase of their chemical systems (Methods).
        $\Eh$ is measured against the DFT hull of the known MP phases.
        \textbf{a}, DFT vs. MLIP $\Eh$ for the 642 candidates excluding Gd and Yb (orange: binaries, blue: ternaries).
        The triangle marks LuCo$^{3}$, an outlier above 150~meV~atom\textsuperscript{$-$1}.
        \textbf{b}, Cumulative DFT $\Eh$: 69\,\% of the candidates lie below the hull of known phases (52\,\% of binaries, 75\,\% of ternaries), and 99.8\,\% lie within 100~meV~atom\textsuperscript{$-$1}.
        Examples of four candidates confirmed to be below the existing MP convex hull, each with the DFT convex hull of its chemical system and its DFT-relaxed structure:
        \textbf{c}, Pd$_4$W,
        \textbf{d}, Zr$_3$Pt
        \textbf{e}, Ta$_2$ZnOs$_3$ (new polymorph below the known Ta$_2$ZnOs$_3$), and
        \textbf{f} ScZnCu.
        None of these four examples matches a structure in MP, AFLOW or Alexandria after relaxation.
    }
    \label{fig:7}
\end{figure}

\section{Discussion}

Pauling separated the contraction of intermetallics into an electronic and a geometric part, but focused only on the first of these terms.\cite{Pauling1987}
Similarly, models of solid solutions tended to fit the electronic part on a per-system basis.\cite{King1966,Lubarda2003}
Though approximate, a hard-sphere packing factor provides the missing geometric part as an aid to (meta)stability prediction, as dense packing, high symmetry and proximity to the hull tend to occur together.
Elements that deviate from these trends are those whose valence or magnetic state is not fixed by composition, e.g., Ce, Eu and Yb, with variable 4f occupancy, and Cr and Mn, with strong magnetovolume effects.
The same elements also challenge universal MLIPs and reference DFT calculations, and typically require careful examination.
Nevertheless, most of our candidates lie outside these systems, and the descriptor finds new structures even in well-explored composition spaces, as discussed below.

Along with oxides, binary and ternary compounds of the d-block metals are among the most systematically searched parts of inorganic chemistry.\cite{Curtarolo2005,Hart2013,Curtarolo2012,Saal2013,Schmidt2023,Merchant2023,ye2022novel}
Despite these decades-long studies, it is remarkable that a simple geometrical descriptor is able to find structures below the energy hull of known phases.
Though much interest has been dedicated to richer composition spaces,\cite{Merchant2023} this shows that there are plenty of structures that principled enumerations have overlooked.
Such a claim, however, depends on two choices that discovery studies rarely state explicitly.
The first is about claims of novelty: as noted by Cheetham and Seshadri, a structure that is new to one database is often a close analogue of an entry in another, and apparent novelty shrinks considerably once several databases are compared.\cite{Cheetham2024}
The second is the level of theory at which stability is judged, because hull energies from machine-learned potentials do not always hold at the DFT level.\cite{Bartel2020}
In our case, we avoided these issues by comparing all candidates across multiple databases, and recomputing candidates the competing known phases with the r$^2$SCAN DFT settings as the Materials Project (Methods), placing them on a common energy scale and avoiding inconsistencies from heterogeneous calculations.
However, the $E_h$ vcalues identify only stable phases at 0 K, so the stability metric in this work is not necessarily a measure of synthesizability.\cite{Sun2016}
Finally, our candidates are new compositions in known structure types rather than new structure types altogether, which we regard as the realistic scope of a screen considering that new structure types are rare.\cite{Pauling1929}

One limitation of this work is that chemical disorder is not accounted for, as is common in virtual screening methods based on 0~K energies.
The La--Tb system illustrates the problem, where the ground state structure for both elements is the $P6_3/mmc$ space group.
As these two elements can form a solid solution, an ordered La--Tb structure proposed by our method has essentially the same space group once element identities are removed.
Nevertheless, when our method identifies structures with low $E_h$ and discrepant radii, this is a potential indication that an ordered structure is favored.
When radii are similar (e.g., La-Tb above), structures may actually form a disordered alloy in practice.\cite{Cheetham2024}
To mitigate these issues, many of the candidates we consider novel adopt Bravais lattices and symmetries that differ from those of their end members (e.g., Fig.~\ref{fig:7}c--f), and are therefore less unlikely to be simple ordered variants of a solid solution.
In some cases, such as the Pd--W binary shown in Fig.~\ref{fig:7}c, sharp features in the phase diagram leading to a peritectic reaction may be related to the favorable formation of these phases.

Beyond the proposal of candidates per se, our packing strategy provides a non-generative baseline against which discovery methods can be judged.
Hit rates of generative and machine-learned screenings are usually reported without physical references for how often a simple rule succeeds in the same chemical space,\cite{Szymanski2025} though this has been changing recently.\cite{negishi2026substitution}
A packing-based screening endeavor requires no training data and very little computational effort (essentially Monte Carlo moves).
Although this work tests these principles on intermetallics, similar ideas could be extended to non-metallic systems as well or even inform physics-based rules for generative models.
Packing is also complementary to valence rules, which have been used to constrain the compositions of generated ionic materials.\cite{Cheng2026}
Furthermore, while the promising candidates have been validated with DFT, realizing them may still require constraints beyond 0~K stability, such as suitable synthesis routes.
Even so, the large number of new candidates within a typical range of metastability (up to 100~meV~atom$^{-1}$ above the hull) outlines promising directions for designing new materials.
Finally, our packing approach may be extended to hierarchical structures formed by strain in high-entropy systems,\cite{zhang2026strain} potentially relating compositional (dis)order to order parameters not typically considered in intermetallics.

\section{Conclusion}

We have shown that the geometric part of the volume contraction of intermetallics, which Pauling recognised but set aside, can be approximated by a hard-sphere packing factor computed at a fixed space group.
Dense packing is shown to be a necessary condition for strong contraction, and both are associated with materials near the convex hull of energies.
Composition alone cannot distinguish polymorphs, however.
Using these principles, we produced packing maps of all binary and ternary prototypes, showing how known compounds tend to lie near the maxima of packing for each set of radii.
Used only to rank prototypes for each composition, packing selects candidates closer to the convex hull than random or loosely packed choices and yields hundreds of structures validated by DFT to be below the hull of known phases.
These results highlight the existence of novel candidates even in binary and ternary systems that have been searched for decades.
Because the descriptor requires no training data and little computation, it offers a physically interpretable baseline against which generative and machine-learned discovery can be measured, and a starting point for combining geometric rules with electronic and valence constraints in other classes of materials.

\clearpage
\section{Methods}\label{sec:methods}

\subsection{Initial dataset and volume deviation}\label{sec:m1}

We retrieved every binary and ternary compound made only of the 42 d-block and lanthanide metals (Sc--Zn, Y--Cd, La--Lu without Pr, and Hf--Au) from the Materials Project (MP),\cite{Jain2013} release 2025.06.09: 3,391 binaries and 5,324 ternaries.
Formation energies ($E_\mathrm{f}$) and energies above the hull ($\Eh$) are MP's corrected values.
For a compound with atomic fractions $x_i$ and volume per atom $V$, the Zen's-law volume is $V_\mathrm{Zen} = \sum_i x_i V_i$,\cite{Zen1956} where $V_i$ is the volume per atom of element i in its MP ground state, and the volume deviation is $\DV = (V - V_\mathrm{Zen})/V$, negative for a contraction.
The degree of mixing of a compound with n elements is related to its normalised configurational entropy, $S/S_\mathrm{max} = -\sum_i x_i \ln x_i / \ln n$.
A family of 498 hypothetical four-site Immm ternaries with $\DV$ $\approx$ +92\% and $\Eh$ $>$ 1 eV~atom$^{-1}$ is kept in the data but falls outside the $\DV$ window of $-$40\% to +20\% used for the composition model and for the candidate search.

\subsection{Composition-only machine learning baseline}
\label{sec:m2}

Each compound is described by 19 composition-weighted means of MagPie elemental properties,\cite{Ward2016} computed with matminer.\cite{Ward2018}
Gradient-boosted trees, as implemented in XGBoost (version 2.1.4),\cite{Chen2016} predict $\DV$ for the 8,197 compounds inside the $\DV$ window.
The models minimize the squared error over 100 boosting rounds without early stopping, with a learning rate of 0.3, a maximum tree depth of 6, a minimum child weight of 1, and an L2 regularization strength of 1.
No L1 regularization, minimum split loss, or row or column subsampling was applied, and splits were found with the histogram method using 256 bins.
These values are the defaults of this XGBoost version and were not tuned.
To test whether the relation learned from some chemistries transfers to others, each element X is held out: the model is trained on all compounds without X and tested on all compounds with X, and the Pearson correlation coefficient $r$ and mean error are reported per element.
The same test using the packing factor as a feature and with other filters on $\DV$ and $\Eh$ is available in the Supplementary Information.

\subsection{Structural analysis and packing factor}
\label{sec:m3}

\noindent\textbf{Hard-spheres packing.}
Each atom is treated as a hard sphere with a fixed element-specific van der Waals radius $r_i$ (Table~\ref{tab:S_vdw_radii}).
When computing the packing per prototype, fractional coordinates are held fixed and lattice parameters are scaled while preserving the symmetry and Bravais lattice of the system.
A cell is feasible when the distance $d_{ij}$ between all pairs of atoms $i,j$, periodic images included, satisfies $d_{ij} \geq r_i + r_j + \delta$ with $\delta = 10^{-4}$~\AA{}, and its packing factor is $\phi = \sum_i \tfrac{4\pi}{3} r_i^3 / V_\mathrm{cell}$.
The packing factor is computed by first scaling all lattice vectors by $\lambda = \max_{ij}\,(r_i + r_j + \delta)/d_{ij}$, bringing the cell to its first contact.
This isotropic cell is the densest one for cubic and trigonal cells.
For the other crystal systems the conventional axes, obtained from spglib\cite{Togo2024} by a change of basis without symmetrisation, are scaled independently with the angles fixed: (a, a, c) for tetragonal and hexagonal cells and (a, b, c) otherwise.

As a second step, the densest cell is found with Monte Carlo moves within the simulated annealing method.
Each move adds a Gaussian step of width $\sigma$ to every log scale factor.
Moves that create overlaps between spheres are rejected, moves that lower the volume are accepted, and moves that raise it are accepted with probability $\exp(-\Delta \ln V/T)$.
Within each cycle, $T$ falls geometrically from 0.08 to $10^{-4}$ and $\sigma$ from 0.06 to 0.0025.
Each cycle restarts from the best cell found so far, each independent restart begins at the isotropic cell, and the smallest feasible cell over all restarts gives $\phi$.
For each MP compound, the effort (steps $\times$ cycles $\times$ restarts) is 15,000 $\times$ 15 $\times$ 12 for binaries and 8,000 $\times$ 8 $\times$ 5 for ternaries, and a move is also rejected if spglib  assigns the new cell a space group other than the original (with symmetry tolerances of 0.1~\AA{}, 5$^\circ$).

\noindent\textbf{Prototype assignment.}
Two structures share a prototype when they have the same stoichiometry, Pearson symbol and space group, and their elements occupy the same Wyckoff positions.
We encode this in an AFLOW-style label\cite{Mehl2017} computed from each compound's spglib symmetry at MP's tolerances.
Elements are anonymised and ordered by count, so A is the minority element of a binary and C the most abundant element of a ternary.
Because Wyckoff letters depend on the choice of origin and axes, the label is the minimum over all equivalent descriptions of the cell, which makes it independent of how the structure is stored.
The dataset in this study contains 336 binary and 584 ternary prototypes.

\noindent\textbf{Packing curves.}
For each prototype, $\phi$ was computed as a function of the radius ratios of its element roles: $\alpha = r_A/r_B$ for binaries, and $\alpha_A = r_A/r_C$ and $\alpha_B = r_B/r_C$ for ternaries.
Binary prototypes were swept over $\alpha = 0.40$--1.80 in steps of 0.02 with an effort of 15,000 $\times$ 15 $\times$ 12, and ternary prototypes over $\alpha_A, \alpha_B = 0.50$--1.80 in steps of 0.05 with an effort of 5,000 $\times$ 5 $\times$ 3.
Stoichiometries and prototypes shown in Figs.~\ref{fig:4},\ref{fig:5} are those with the most prototypes or compounds for clarity only.
Full selection rules are given in the SI.

\subsection{Proposing candidate structures}\label{sec:m6}

\noindent\textbf{Structural stability with MLIP.}
Densely packed candidates were relaxed with the universal machine learning interatomic potential (MLIP) TACE-OAM\cite{Xu2025TACE} through its ASE calculator.\cite{Larsen2017}
Relaxation was performed using the FIRE algorithm for up to 60 steps to a maximum force of 0.08 eV~\AA{}$^{-1}$, then BFGS on positions and cell (FrechetCellFilter) for up to 300 steps to 0.02 eV~\AA{}$^{-1}$.
Reference configurations are every compound of the dataset in the candidate's chemical system or a subsystem, plus the elemental ground states, relaxed with the same settings.
Convex hulls were built with pymatgen's PhaseDiagram,\cite{Ong2013} and each candidate's $\Eh$ is measured against the hull of the references alone, so that the hull is the same for every selection rule.

\noindent\textbf{Structural stability with DFT.}
All 2,835 candidate and relevant existing binary and ternary systems in the MP dataset were recomputed using density functional theory (DFT) calculations.
The calculations used the Vienna Ab initio Simulation Package (VASP) version 6.6.1\cite{Kresse1996a,Kresse1996b} within the projector augmented-wave method.\cite{Blochl1994,Kresse1999}
The r$^2$SCAN meta-GGA functional\cite{Furness2020} was used following the Materials Project's r$^2$SCAN settings for metals (pymatgen's MPScanRelaxSet\cite{Ong2013}), including a kinetic energy cutoff of 680 eV and $\Gamma$-centered $k$-point meshes with a maximum spacing of 0.22~\AA$^{-1}$ (including the factor of $2\pi$).
Calculations were spin-polarized and used second-order Methfessel--Paxton smearing with a width of 0.2 eV.
Atomic positions and cells were fully relaxed until forces were below 0.02 eV/\AA, with an electronic convergence criterion of $10^{-5}$ eV.
The PBE v6.4 pseudopotentials were employed instead of the default v5.4 set, with the element-specific choices of the MP settings.
As in MP, the lanthanide 4f electrons are in the core except for Ce, Eu, and Gd (La has no occupied 4f states), and Yb uses the trivalent Yb\_3 potential.
Gd calculations converged to inconsistent magnetic states, and Yb systems are analysed separately (SI) because TACE ranks their known phases poorly and the trivalent Yb potential shrinks many of their cells.

\noindent\textbf{Structural novelty with DFT.}
Relaxed candidates were compared with database structures of the same composition using pymatgen's StructureMatcher\cite{Ong2013} with the tolerances: 0.2 in fractional lattice lengths, 0.3 of the mean free length per atom in site positions, 5$^\circ$ in angles, with primitive cells, volume scaling and supercells allowed.
A candidate is considered known if it matches a structure in MP\cite{Jain2013} (the 2025 data and the live database, version 2026.04.13, including MP's GNoME-derived entries), any public GNoME release\cite{Merchant2023} (2023-11-29 to 2024-12-09), AFLOW\cite{Curtarolo2012,Esters2023} (ICSD-derived entries and the LIB2/LIB3 prototype decorations, through the AFLUX API) or Alexandria\cite{Schmidt2022,Schmidt2023} (the December 2024 release, from the LeMat-Bulk mirror\cite{Siron2025}).
Otherwise, structures are considered novel.

\section*{Data and code availability}\label{sec:m9}

The full data and code used to produce the results and figures in this work is available on FigShare under the DOI: \href{https://doi.org/10.6084/m9.figshare.35465095}{10.6084/m9.figshare.35465095}
The following software packages were used in this work: pymatgen,\cite{Ong2013} spglib,\cite{Togo2024} ASE,\cite{Larsen2017} matminer,\cite{Ward2018} XGBoost,\cite{Chen2016} NumPy,\cite{Harris2020} pandas,\cite{McKinney2010} matplotlib\cite{Hunter2007} and VASP.\cite{Kresse1996a,Kresse1996b}

\section*{Acknowledgment}

This work was supported by the U.S. Department of Energy (DOE), Office of Science, Office of Basic Energy Sciences under Award Number DE-SC0025642.
This research used resources of the Argonne Leadership Computing Facility, which is a U.S. Department of Energy Office of Science User Facility operated under contract DE-AC02-06CH11357.

\section*{Conflicts of Interest}

The authors have no conflicts to disclose.


\clearpage
\beginsupplement
\beginsuppinfo

\section{Supplementary Text}

\subsection{Composition-only prediction of volume deviation}\label{si:extrap}

\begin{figure}[htb!]
    \centering
    \includegraphics[width=\linewidth]{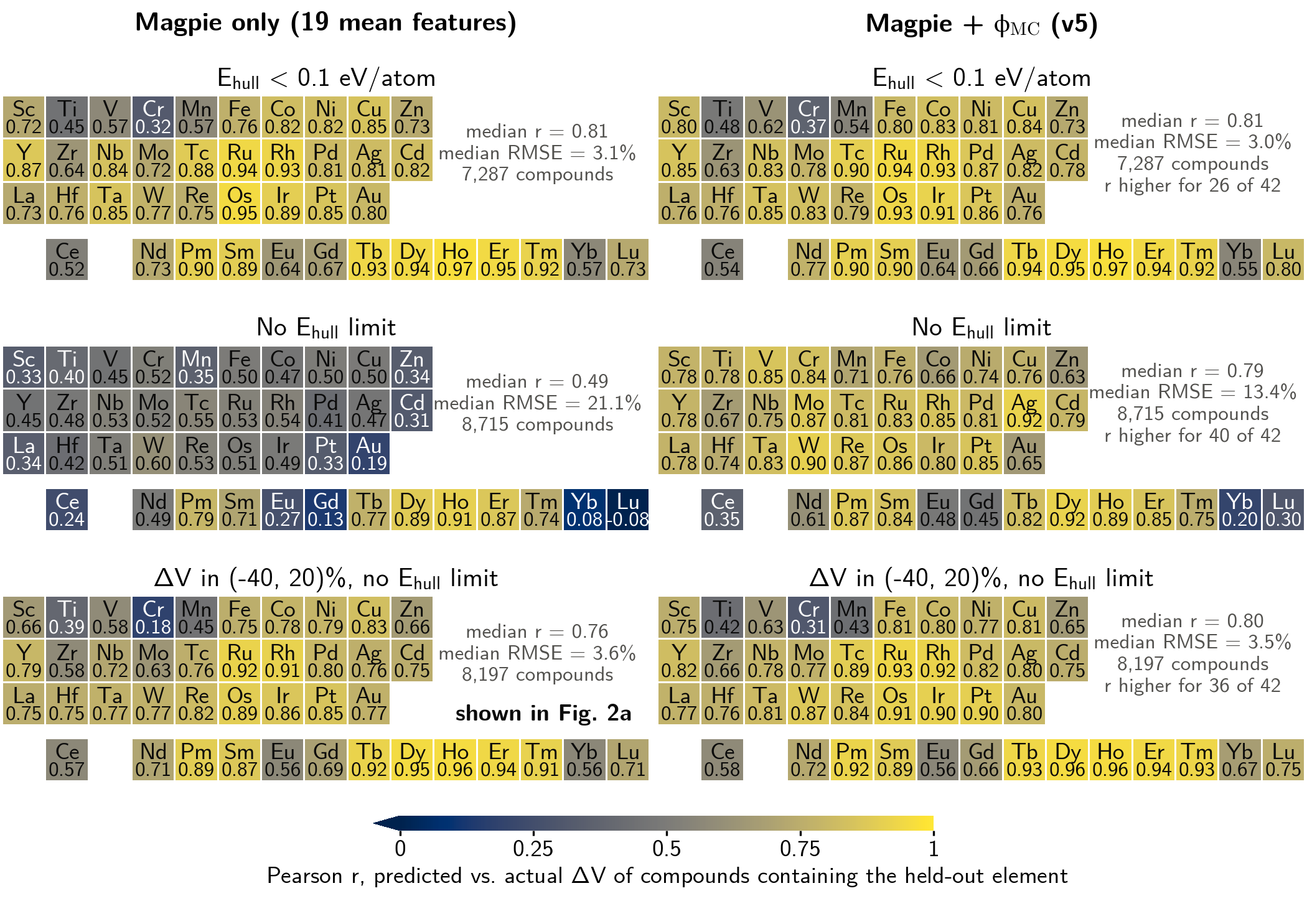}
    \caption{\textbf{Element extrapolation of $\DV$ with and without the packing factor.} Pearson r between predicted and actual $\DV$ of the compounds containing each held-out element, for gradient-boosted trees trained on the 19 composition-weighted Magpie means (left) or with the Monte Carlo packing factor $\phi_\mathrm{MC}$ added (right). Rows: compounds with $\Eh < 0.1$~eV~atom$^{-1}$ (7,287), all compounds (8,715), and compounds with $\DV$ between $-40$\,\% and +20\,\% (8,197; the configuration of Fig.~\ref{fig:2}a). The median r, the median root-mean-square error and the number of elements whose r rises with $\phi_\mathrm{MC}$ are given beside each table. Hg and Pr are absent from the data set.}
    \label{fig:S_extrap_phi}
\end{figure}

\begin{figure}[htb!]
    \centering
    \includegraphics[width=0.6\linewidth]{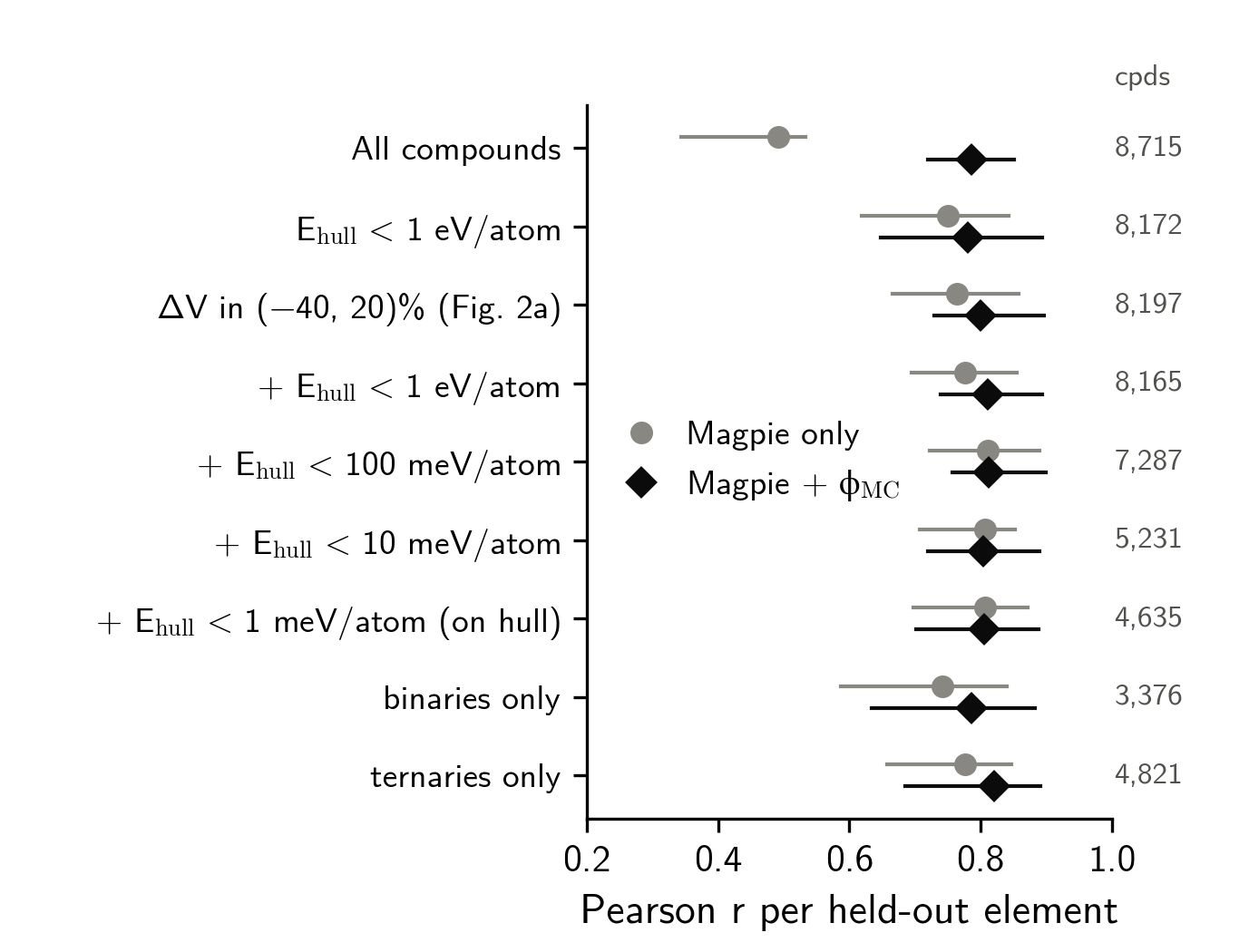}
    \caption{\textbf{Element extrapolation of $\DV$ under different data filters.} Median Pearson r between predicted and actual $\DV$ over the 42 held-out elements (markers), with the interquartile range across elements (whiskers), for models trained on Magpie features only (grey circles) or with $\phi_\mathrm{MC}$ added (black diamonds). Rows prefixed with + add an $\Eh$ limit to the $\DV$ window of $-40$\,\% to +20\,\% used in Fig.~\ref{fig:2}a; ``binaries only'' and ``ternaries only'' use the same $\DV$ window. Right: number of compounds in each subset.}
    \label{fig:S_extrap_filters}
\end{figure}

The element-holdout test was repeated with the per-material packing factor $\phi$ as a twentieth feature (Fig.~\ref{fig:S_extrap_phi}) and on subsets of the MP data restricted by $\Eh$, by $\DV$ and by the number of elements (Fig.~\ref{fig:S_extrap_filters}), with the same model and seed. Restricting the data to compounds near the convex hull raises the median r of the composition-only model from 0.76 to 0.81 ($\Eh < 0.1$~eV~atom$^{-1}$), and it stays at 0.81 for compounds on the hull. Without any filter the median r falls to 0.49, because of a family of 498 hypothetical four-site $Immm$ ternaries with $\Eh > 1$~eV~atom$^{-1}$ and $\DV \approx +92$\,\%. Once these are excluded, adding $\phi$ raises the median r by 0.02--0.03, and the gain vanishes for compounds within 0.1~eV~atom$^{-1}$ of the hull.

\subsection{Hard-sphere radii}\label{si:radii}

Each element is a hard sphere with its van der Waals radius as tabulated in the PubChem periodic table (Table~\ref{tab:S_vdw_radii}). Because the lattice is scaled until the spheres touch, the packing factor depends only on the ratios of the radii, not on their absolute scale.

\begin{table}[htb!]
\centering
\caption{\textbf{Van der Waals radii used for the hard-sphere packing factor.} Radii $r_i$ of the 42 elements in the data set, from the PubChem periodic table.}
\label{tab:S_vdw_radii}
\begin{tabular}{rlr|rlr|rlr}
\hline
Z & El. & $r_i$ (\AA) & Z & El. & $r_i$ (\AA) & Z & El. & $r_i$ (\AA) \\
\hline
21 & Sc & 2.11 & 43 & Tc & 2.09 & 66 & Dy & 2.29 \\
22 & Ti & 1.87 & 44 & Ru & 2.07 & 67 & Ho & 2.16 \\
23 & V & 1.79 & 45 & Rh & 1.95 & 68 & Er & 2.35 \\
24 & Cr & 1.89 & 46 & Pd & 2.02 & 69 & Tm & 2.27 \\
25 & Mn & 1.97 & 47 & Ag & 1.72 & 70 & Yb & 2.42 \\
26 & Fe & 1.94 & 48 & Cd & 1.58 & 71 & Lu & 2.21 \\
27 & Co & 1.92 & 57 & La & 2.40 & 72 & Hf & 2.12 \\
28 & Ni & 1.63 & 58 & Ce & 2.35 & 73 & Ta & 2.17 \\
29 & Cu & 1.40 & 60 & Nd & 2.29 & 74 & W & 2.10 \\
30 & Zn & 1.39 & 61 & Pm & 2.36 & 75 & Re & 2.17 \\
39 & Y & 2.19 & 62 & Sm & 2.29 & 76 & Os & 2.16 \\
40 & Zr & 1.86 & 63 & Eu & 2.33 & 77 & Ir & 2.02 \\
41 & Nb & 2.07 & 64 & Gd & 2.37 & 78 & Pt & 2.09 \\
42 & Mo & 2.09 & 65 & Tb & 2.21 & 79 & Au & 1.66 \\
\hline
\end{tabular}
\end{table}

\subsection{Validation of the Monte Carlo packing factor}\label{si:mc}

\begin{figure}[htb!]
    \centering
    \includegraphics[width=\linewidth]{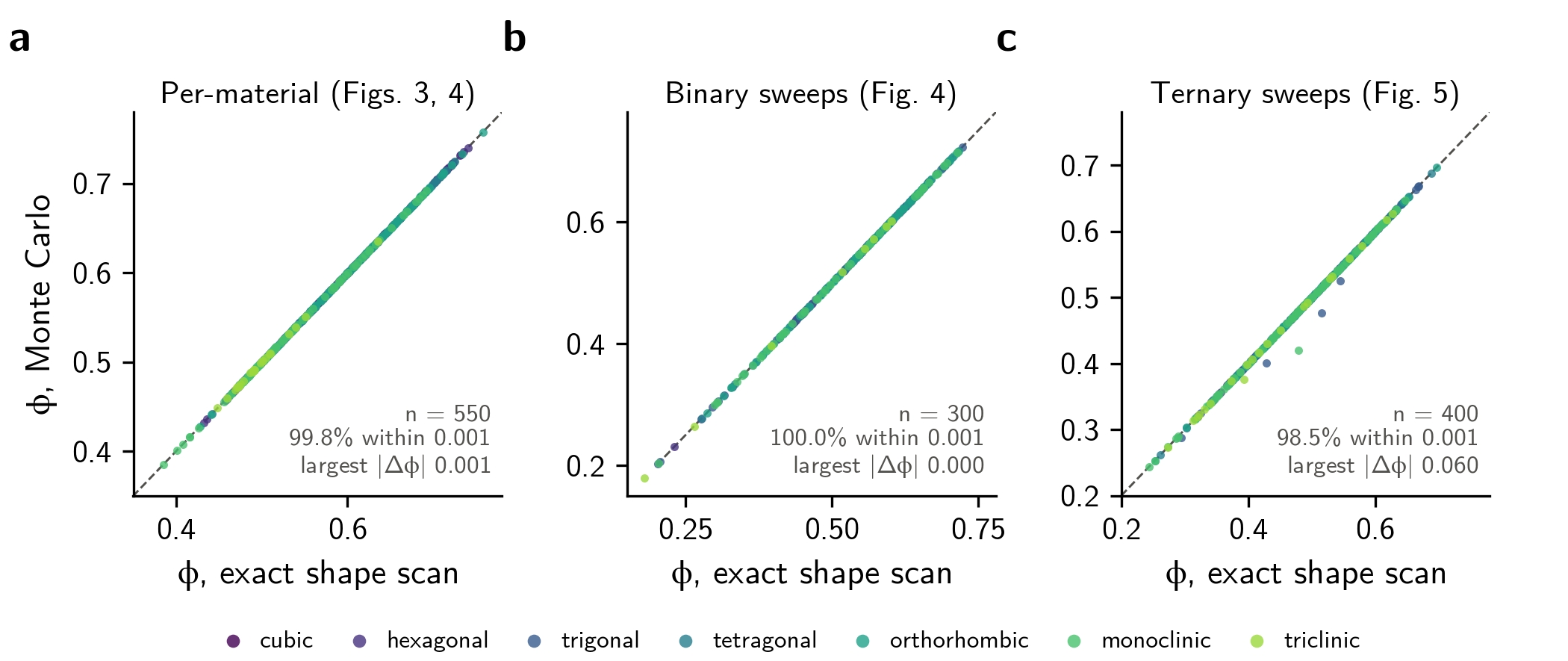}
    \caption{\textbf{Monte Carlo packing factor against an exact cell-shape scan.} \textbf{(a)} Per-material $\phi$ of 550 MP compounds (Figs.~\ref{fig:3},\ref{fig:4}). \textbf{(b)} 300 points of the binary prototype sweeps (Fig.~\ref{fig:4}). \textbf{(c)} 400 points of the ternary prototype sweeps (Fig.~\ref{fig:5}). Points are coloured by crystal system; dashed line: parity.}
    \label{fig:S_mc_validation}
\end{figure}

The Monte Carlo search described in the Methods was compared with an exact scan over cell shapes for random samples of the per-material values and of the binary and ternary sweeps (Fig.~\ref{fig:S_mc_validation}). The two agree to within 0.001 for 99.8\,\% of the materials, all binary sweep points and 98.5\,\% of the ternary sweep points. The largest ternary miss, 0.06, occurs in low-symmetry types; every ternary map shown was therefore checked against the exact scan.

\subsection{Further binary and ternary prototype sweeps}\label{si:sweeps}

\begin{figure}[htb!]
    \centering
    \includegraphics[width=0.85\linewidth]{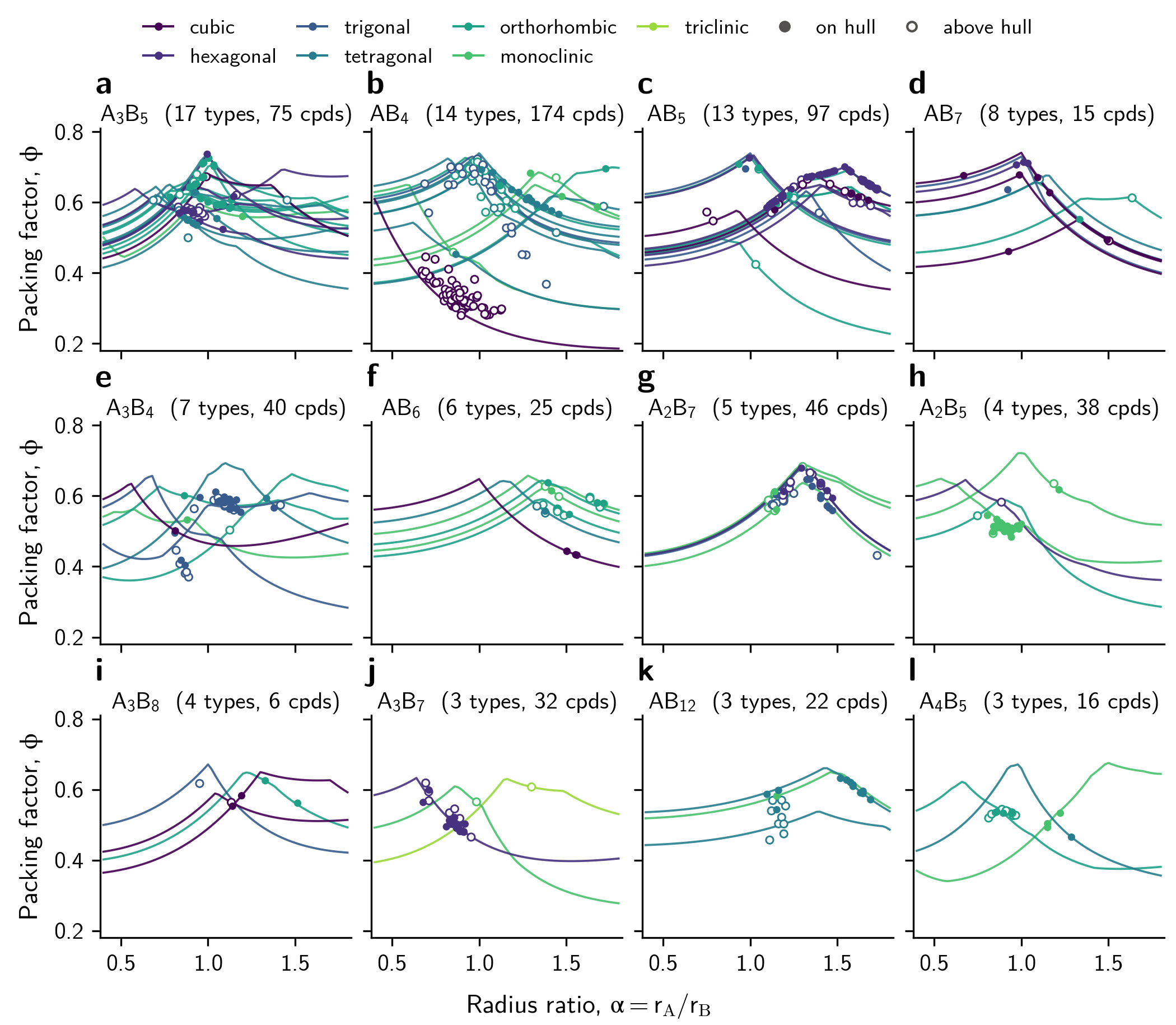}
    \caption{\textbf{Packing of the binary prototypes of twelve further stoichiometries.} $\phi$ against the radius ratio $\alpha = r_A/r_B$ for every prototype of the stoichiometries ranked fifth to sixteenth by number of prototypes, after the four of Fig.~\ref{fig:4}: \textbf{(a)} A$_3$B$_5$, \textbf{(b)} AB$_4$, \textbf{(c)} AB$_5$, \textbf{(d)} AB$_7$, \textbf{(e)} A$_3$B$_4$, \textbf{(f)} AB$_6$, \textbf{(g)} A$_2$B$_7$, \textbf{(h)} A$_2$B$_5$, \textbf{(i)} A$_3$B$_8$, \textbf{(j)} A$_3$B$_7$, \textbf{(k)} AB$_{12}$ and \textbf{(l)} A$_4$B$_5$. Titles give the number of prototypes and of MP compounds. Curves are coloured by crystal system. Markers: MP compounds of each stoichiometry at their own $\alpha$ and per-material $\phi$, filled on the hull and open above it. The cubic AB$_4$ compounds lying above their curve in (b) are hypothetical compounds of a prototype with free coordinates, whose curve is computed from a single representative.}
    \label{fig:S_binary_sweeps}
\end{figure}

\begin{figure}[htb!]
    \centering
    \includegraphics[width=0.75\linewidth]{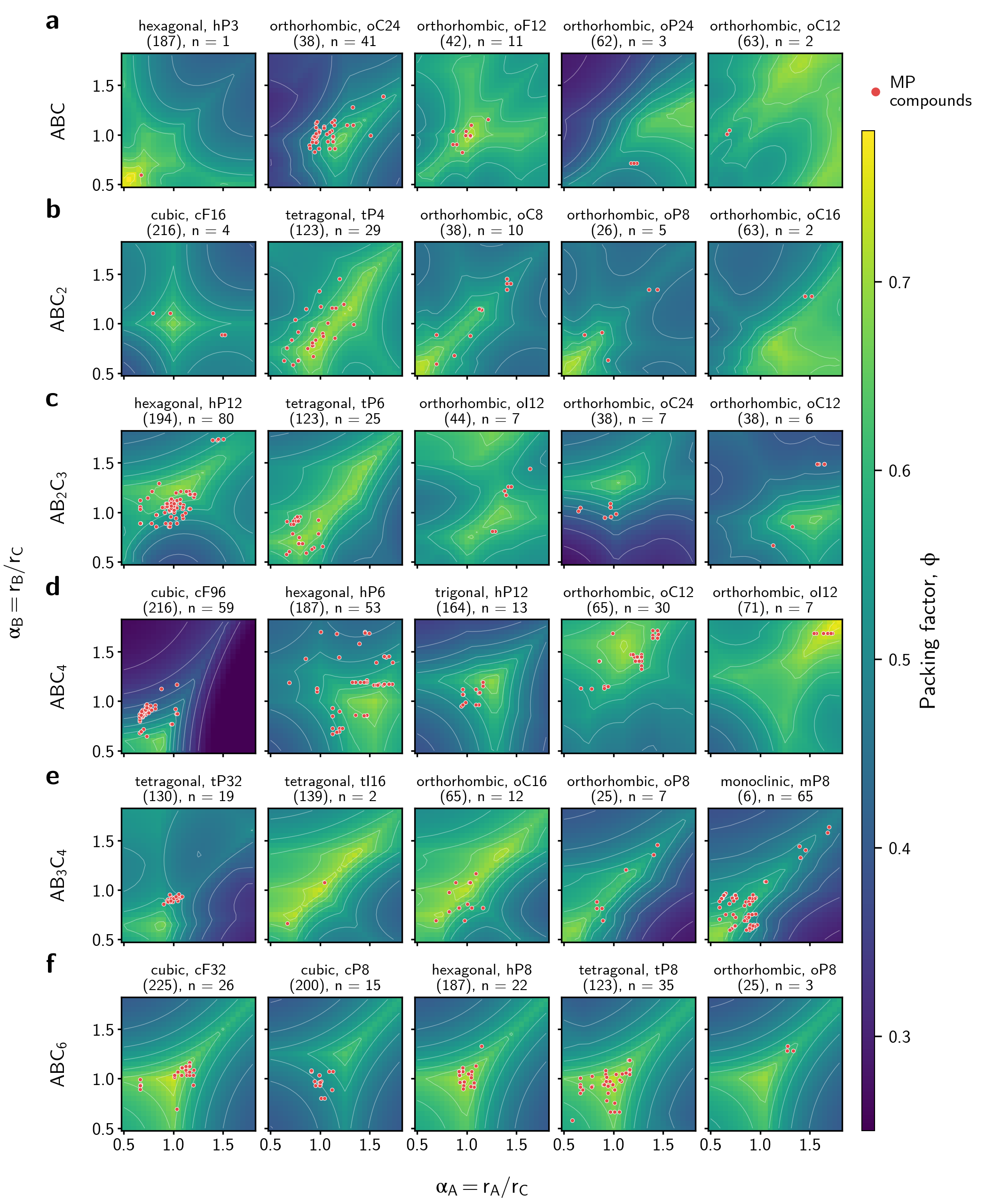}
    \caption{\textbf{Packing maps of further ternary prototypes.} $\phi$ as a function of $\alpha_A = r_A/r_C$ and $\alpha_B = r_B/r_C$, arranged as in Fig.~\ref{fig:5}: each row is one stoichiometry, ABC (a), ABC$_2$ (b), AB$_2$C$_3$ (c), ABC$_4$ (d), AB$_3$C$_4$ (e) and ABC$_6$ (f), and shows the five prototypes of that stoichiometry with the most MP compounds that are not shown in Fig.~\ref{fig:5}, ordered from higher to lower symmetry. Rows (a)--(d) extend the stoichiometries of Fig.~\ref{fig:5}; rows (e) and (f) are the next ternary stoichiometries by number of MP compounds. Only maps that agree with the exact cell-shape scan to within 0.01 are shown (Section~\ref{si:mc}). Titles give the crystal system, Pearson symbol, space-group number and number of MP compounds n. White contours every 0.05 in $\phi$; red dots: MP compounds of each prototype (at most 100 per panel). Values below 0.25 (ABC$_4$ cF96, panel d) are shown in the darkest colour.}
    \label{fig:S_ternary_maps}
\end{figure}

Figures~\ref{fig:S_binary_sweeps} and \ref{fig:S_ternary_maps} extend Figs.~\ref{fig:4} and \ref{fig:5} to the next most populated binary stoichiometries and ternary prototypes.

\subsection{Packing factor and symmetry}\label{si:symmetry}

\begin{figure}[htb!]
    \centering
    \includegraphics[width=\linewidth]{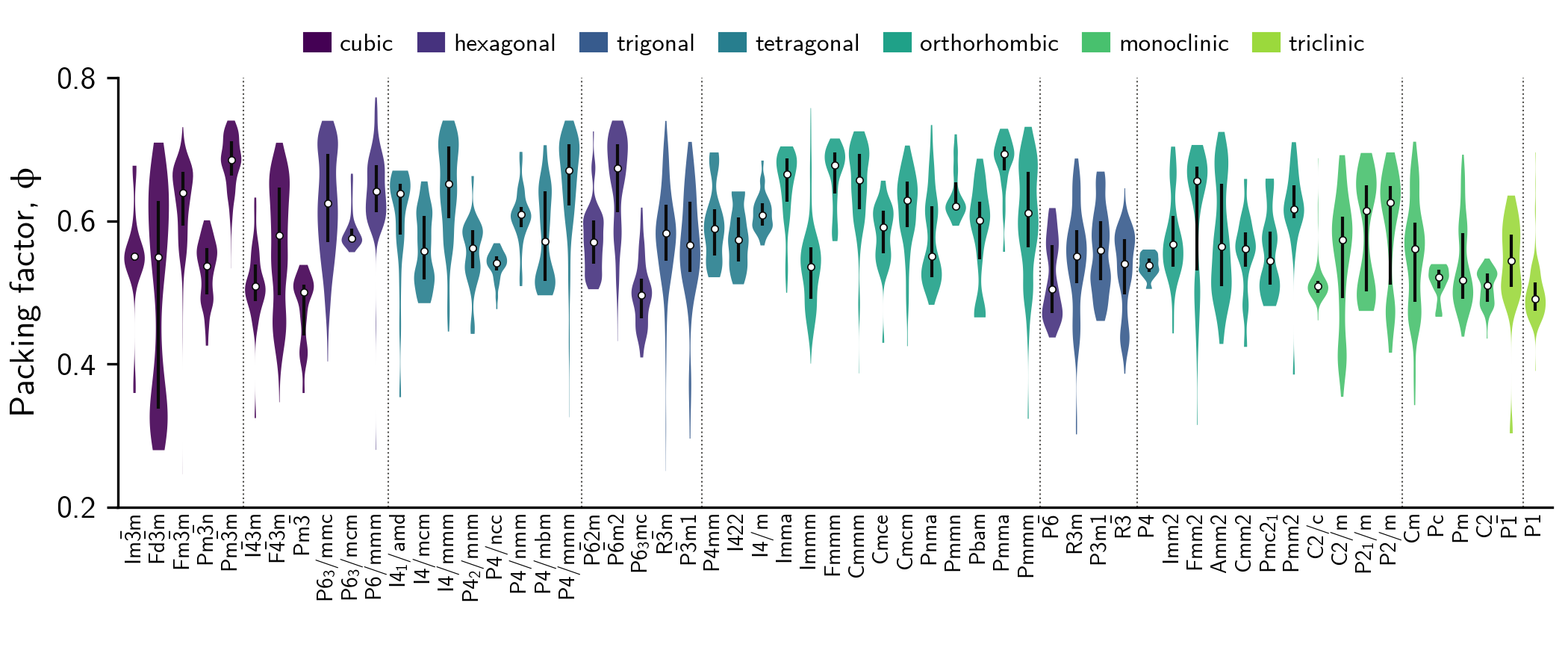}
    \caption{\textbf{Packing factor by space group.} Distribution of the per-material packing factor $\phi$ of the MP compounds in each space group with at least 10 compounds (59 space groups, 8,563 of the 8,715 compounds; violins; bars: interquartile range; dots: median), coloured by crystal system. Space groups are ordered by the order of their point group, from 48 ($m\bar{3}m$) to 1, and by space-group number within the same order; dotted lines separate point-group orders.}
    \label{fig:S_packing_sg}
\end{figure}

\begin{figure}[htb!]
    \centering
    \includegraphics[width=0.85\linewidth]{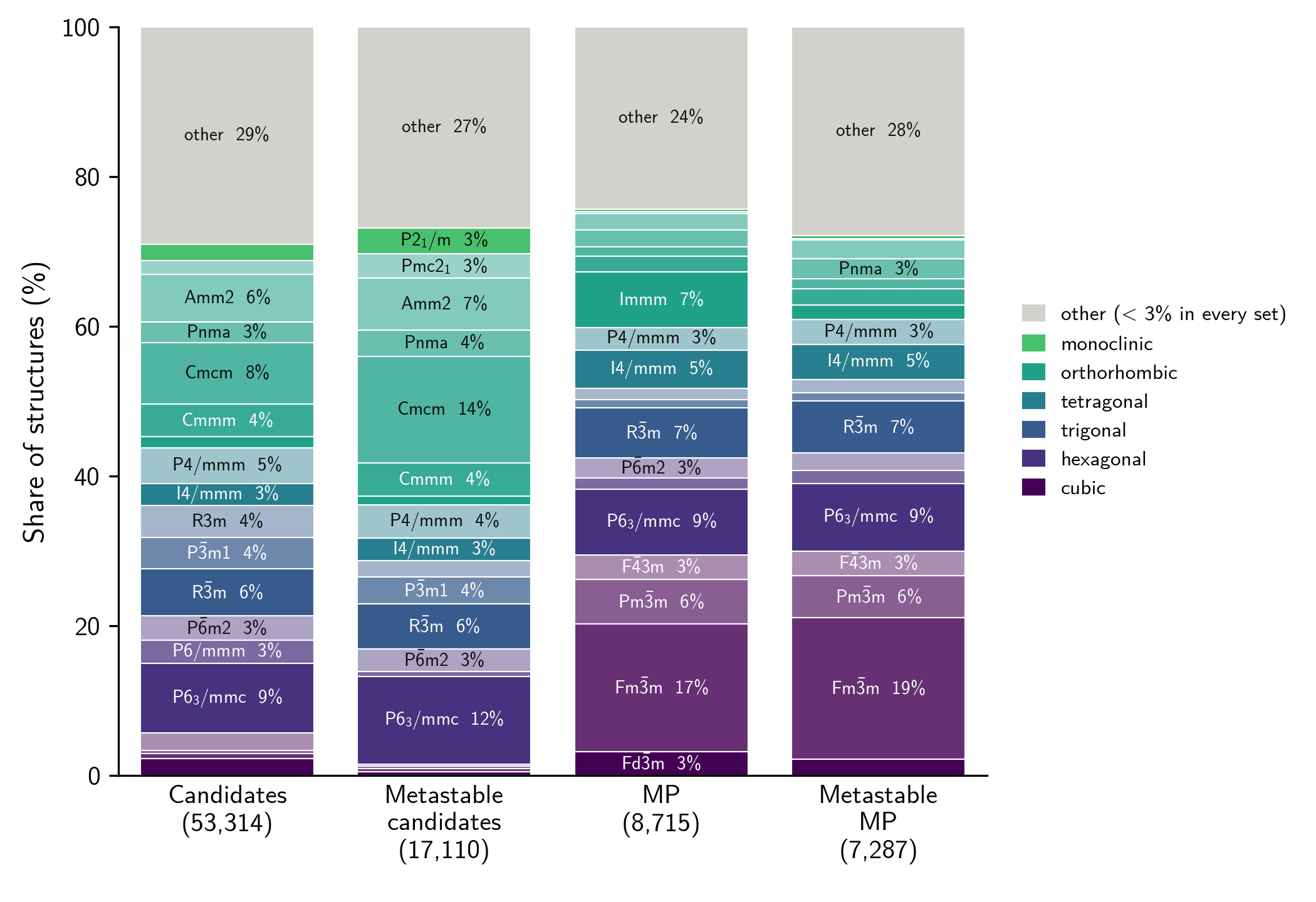}
    \caption{\textbf{Space groups of the candidates and of MP.} Share of each space group among the novel candidates (53,314), the novel candidates within 0.10~eV~atom$^{-1}$ of the TACE hull (metastable, 17,110), all MP compounds (8,715) and the MP compounds within 0.10~eV~atom$^{-1}$ of the hull (7,287). Candidates are assigned the space group of their target prototype. Space groups holding at least 3\,\% of any set are shown, stacked from the highest symmetry (bottom) to the lowest and coloured by crystal system; the rest are pooled as ``other''.}
    \label{fig:S_sg_shares}
\end{figure}

Symmetry is a weak indicator of packing. Across the space groups of the MP compounds, the spread of $\phi$ within a space group is as large as the spread between space groups, and the median $\phi$ is only weakly rank-correlated with the order of the point group (Spearman $\rho = 0.25$; Fig.~\ref{fig:S_packing_sg}). The candidates proposed by packing also differ from MP in their space groups (Fig.~\ref{fig:S_sg_shares}): cubic groups make up 30\,\% of MP but only 4--6\,\% of the candidates, which are richer in orthorhombic and hexagonal groups such as $Cmcm$ and $P6_3/mmc$.

\subsection{Database matches of the candidates}\label{si:novelty}

\begin{figure}[htb!]
    \centering
    \includegraphics[width=\linewidth]{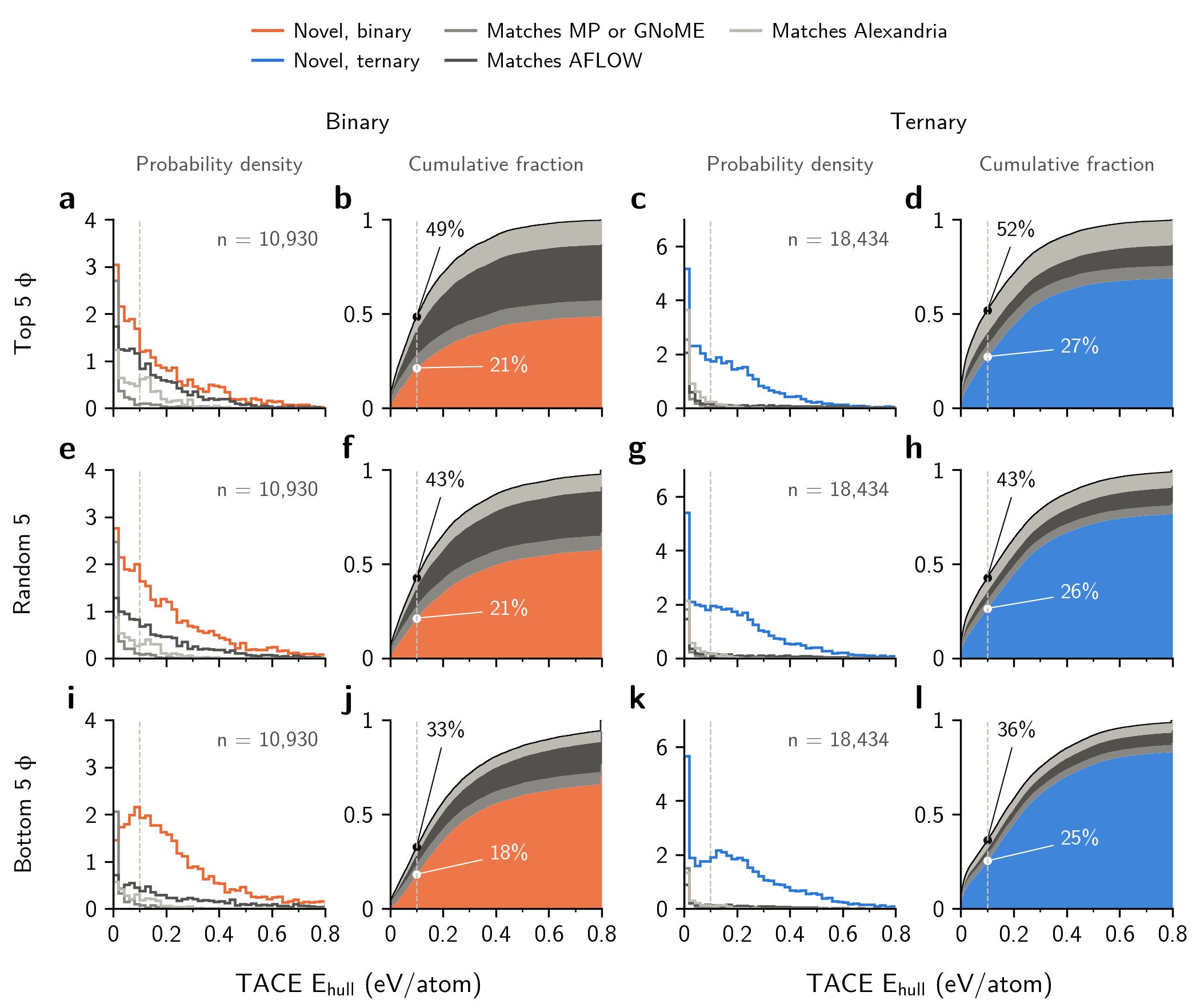}
    \caption{\textbf{TACE stability of the candidates for the three selection rules.} TACE $\Eh$ of the candidates chosen by the densest-five (a--d), random-five (e--h) and least-dense-five (i--l) rules. For binaries and ternaries, each row shows the probability density and the stacked cumulative fraction, normalised to all candidates of the panel; values above 0.8~eV~atom\textsuperscript{$-$1} are counted at the right edge. Orange (binary) and blue (ternary): novel candidates, with no matching structure in MP, the public GNoME releases, AFLOW or Alexandria. Greys: candidates matching a structure in MP or GNoME, AFLOW or Alexandria. Dashed line: 0.10~eV~atom\textsuperscript{$-$1}; percentages give the share within it of all (black) and of novel (white) candidates.}
    \label{fig:S_novelty_cdf}
\end{figure}

Each relaxed candidate was matched against MP, the public GNoME releases, AFLOW and Alexandria (Methods). Table~\ref{tab:S_novelty} and Fig.~\ref{fig:S_novelty_cdf} split the candidates within 0.10~eV~atom$^{-1}$ of the TACE hull by the first database that holds a matching structure. Across the three selection rules, 18--21\,\% of the binary candidates and 25--27\,\% of the ternary candidates are novel and near the hull; AFLOW's prototype decorations account for most of the known binaries, and Alexandria for most of the known ternaries.

\begin{table}[htb!]
\centering
\small
\setlength{\tabcolsep}{4pt}
\caption{\textbf{Database matches of the candidates near the hull.} For each selection rule of Fig.~\ref{fig:6}: number of relaxed candidates, number within 0.10~eV~atom$^{-1}$ of the TACE hull of existing phases, and how those near-hull candidates split by the first database holding a matching structure (StructureMatcher; checked in the order MP, public GNoME, AFLOW, Alexandria). Novel: no match in any database; last column: novel near-hull candidates as a share of all candidates of the row.}
\label{tab:S_novelty}
\begin{tabular}{llrrrrrrrr}
\hline
Rule & System & Candidates & $\Eh \leq 0.10$ & MP & GNoME only & AFLOW & Alexandria & Novel & Novel (\%) \\
\hline
Densest 5 & Binary & 10{,}930 & 5{,}302 & 780 & 0 & 1{,}450 & 747 & 2{,}325 & 21 \\
Densest 5 & Ternary & 18{,}434 & 9{,}575 & 1{,}190 & 1 & 1{,}207 & 2{,}147 & 5{,}030 & 27 \\
Random 5 & Binary & 10{,}930 & 4{,}677 & 734 & 0 & 1{,}067 & 546 & 2{,}330 & 21 \\
Random 5 & Ternary & 18{,}434 & 7{,}877 & 835 & 1 & 868 & 1{,}290 & 4{,}883 & 26 \\
Least dense 5 & Binary & 10{,}930 & 3{,}574 & 621 & 0 & 576 & 385 & 1{,}992 & 18 \\
Least dense 5 & Ternary & 18{,}434 & 6{,}679 & 681 & 1 & 562 & 770 & 4{,}665 & 25 \\
\hline
\end{tabular}
\end{table}

\subsection{Composition-only check of the candidates}\label{si:componly}

The averaged element-holdout models were used to predict $\DV$ for every candidate composition (Methods). A search guided by this prediction keeps most compositions and must relax every eligible prototype of each, so it relaxes 2.5 times as many structures as the densest-five rule while recovering 82\,\% of the novel near-hull candidates that rule found (Table~\ref{tab:S_componly}). The gap is largest for binaries.

\begin{table}[htb!]
\centering
\small
\caption{\textbf{Cost of a composition-only search.} Compositions kept: those whose averaged element-holdout prediction is $\DV_\mathrm{pred} < 0$. Structures: composition--prototype pairs to relax, all eligible prototypes of every kept composition for the composition-only search, and at most five per composition for the densest-five rule. Hits: novel candidates within 0.10~eV~atom$^{-1}$ of the TACE hull. Recovered: share of the densest-five hits whose composition is kept. Yield: hits per structure; for the composition-only search it is a lower bound, because 7,606 pool prototypes were never relaxed.}
\label{tab:S_componly}
\begin{tabular}{lrrr}
\hline
 & All & Binary & Ternary \\
\hline
Compositions & 6,741 & 2,367 & 4,374 \\
Compositions kept (composition-only) & 5,804 & 1,783 & 4,021 \\
Structures, composition-only & 72,624 & 32,348 & 40,276 \\
Structures, densest five & 29,364 & 10,930 & 18,434 \\
Cost ratio & 2.5 & 3.0 & 2.2 \\
Densest-five hits & 7,355 & 2,325 & 5,030 \\
Recovered by composition-only (\%) & 82 & 65 & 90 \\
Yield, composition-only (\%) & 19 & 15 & 22 \\
Yield, densest five (\%) & 25 & 21 & 27 \\
\hline
\end{tabular}
\end{table}

\subsection{DFT validation including Yb systems}\label{si:dft}

\begin{figure}[htb!]
    \centering
    \includegraphics[width=\linewidth]{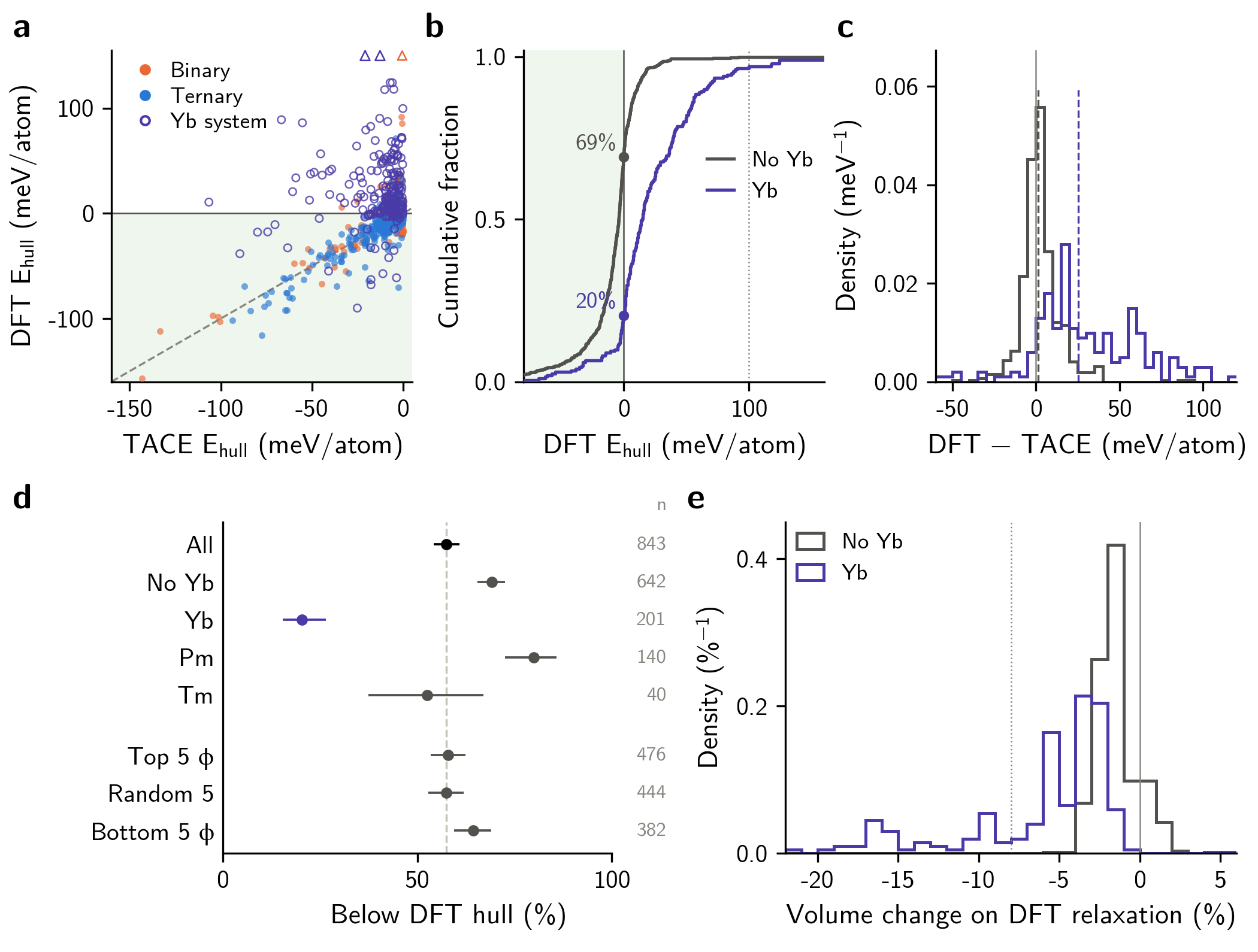}
    \caption{\textbf{DFT check of all candidates outside Gd systems.} The 843 novel candidates that TACE places below the hull of known phases, recomputed with DFT together with the stable MP phases of their chemical systems (Methods; 208 binaries, 635 ternaries, 201 in Yb systems). $\Eh$ is measured against the DFT hull of the MP phases. \textbf{(a)} DFT against TACE $\Eh$: orange binaries, blue ternaries, open violet Yb systems; triangles mark three candidates above 150~meV~atom$^{-1}$. Shaded: below the DFT hull; dashed: parity. Spearman $\rho$ is 0.36 for all candidates and 0.60 without Yb. \textbf{(b)} Cumulative DFT $\Eh$ for Yb systems and the rest, with the share below the hull marked at 0; 99.8\,\% of the candidates outside Yb systems and 97\,\% of those in Yb systems lie within 100~meV~atom$^{-1}$ (dotted). \textbf{(c)} DFT $-$ TACE $\Eh$; dashed lines are the medians, +1~meV~atom$^{-1}$ without Yb and +25~meV~atom$^{-1}$ for Yb systems. \textbf{(d)} Share below the DFT hull by chemistry and by selection rule (top, random and bottom five prototypes by $\phi$; a candidate counts in every rule that picked it), with 95\,\% Wilson intervals and sample sizes n; dashed: all candidates (57\,\%). \textbf{(e)} Volume change of the DFT-relaxed cell against the TACE cell; 23\,\% of the Yb-system candidates shrink by more than 8\,\% (dotted), and none of the others do. After DFT relaxation, 833 of the 843 candidates keep their space group, and 3 relax into a known structure.}
    \label{fig:S_dft_validation}
\end{figure}

\begin{figure}[htb!]
    \centering
    \includegraphics[width=\linewidth]{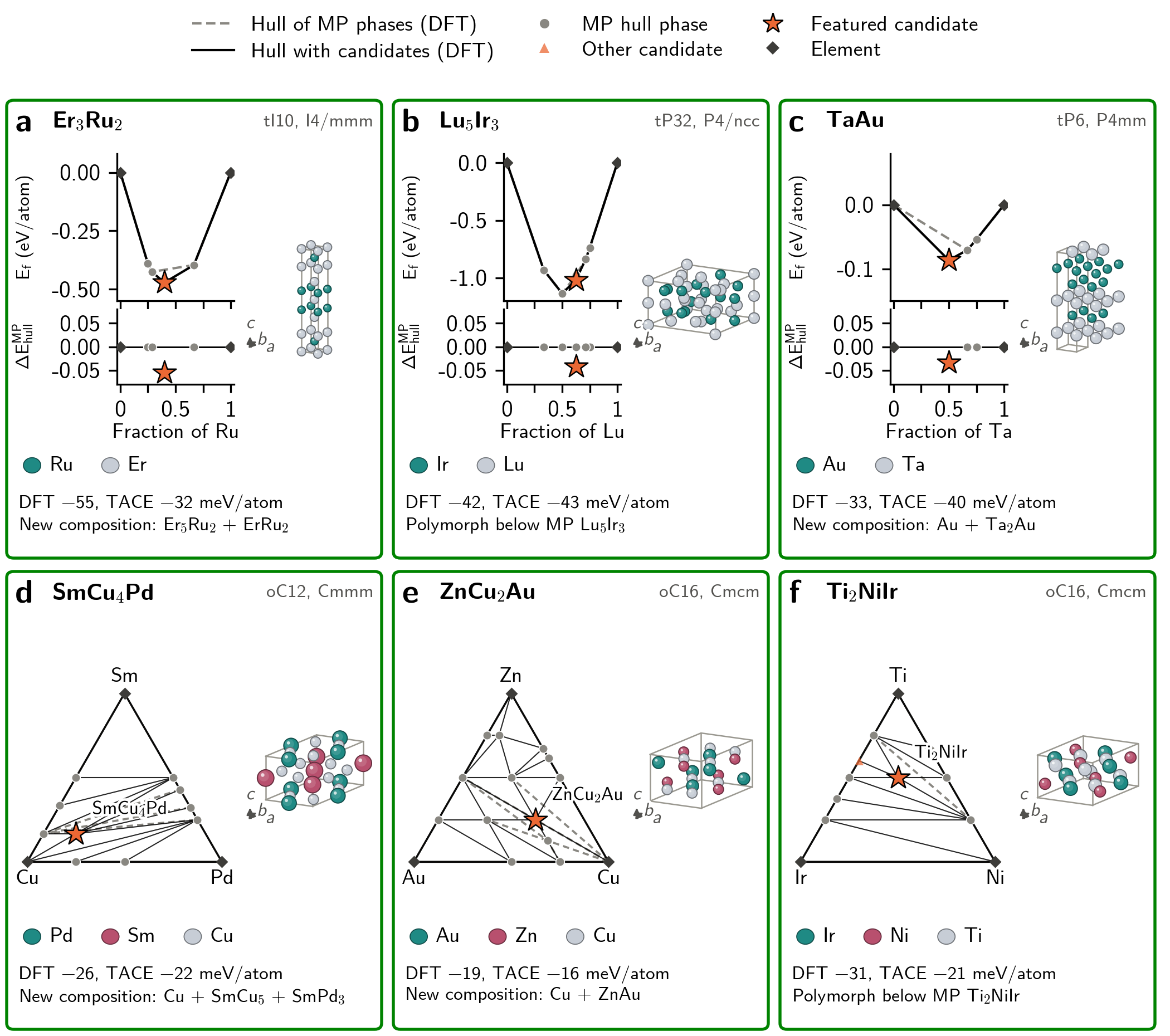}
    \caption{\textbf{Six further candidates confirmed below the DFT hull.} Binaries \textbf{(a)} Er$_3$Ru$_2$, \textbf{(b)} Lu$_5$Ir$_3$ and \textbf{(c)} TaAu, and ternaries \textbf{(d)} SmCu$_4$Pd, \textbf{(e)} ZnCu$_2$Au and \textbf{(f)} Ti$_2$NiIr, shown as in Fig.~\ref{fig:7}. Each panel gives the DFT convex hull of the MP phases (dashed) and with the candidates (solid), the candidate structure with its Pearson symbol and space group, its DFT and TACE $\Eh$, and the phases it lies below.}
    \label{fig:S_dft_examples}
\end{figure}

Figure~\ref{fig:S_dft_validation} shows the DFT results for all candidates outside Gd systems, including the Yb systems left out of Fig.~\ref{fig:7}, and Fig.~\ref{fig:S_dft_examples} shows six more confirmed candidates. TACE ranks the known phases of Yb systems poorly, and the trivalent Yb potential shrinks many of their cells; only 20\,\% of the Yb-system candidates lie below the DFT hull, against 69\,\% of the others.

\end{document}